\documentclass[fleqn,usenatbib]{mnras}
\usepackage{newtxtext,newtxmath}
\usepackage[T1]{fontenc}
\usepackage{graphicx}
\usepackage{subfig}
\usepackage[export]{adjustbox}
\usepackage{amsmath}
\usepackage{xspace}
\usepackage{float}

\graphicspath{{./figures}}

\newcommand{\Zsun}{\ensuremath{{\rm Z}_{\odot}}\xspace}
\newcommand{\Msun}{\ensuremath{\,{\rm M}_{\odot}}\xspace}
\newcommand{\Mgas}{\ensuremath{\,M_{\rm gas}}\xspace}
\newcommand{\HII}{\ensuremath{\ion{H}{II}}\xspace}
\newcommand{\Mstar}{\ensuremath{M_\star}\xspace}
\newcommand{\vrot}{\ensuremath{V_{\rm rot,gas}}\xspace}
\newcommand{\sigmagas}{\ensuremath{\sigma_{\rm gas}}\xspace}
\newcommand{\vcirc}{\ensuremath{V_{\rm circ,max}}\xspace}
\newcommand{\vbysigma}{\ensuremath{\vrot/\sigmagas\xspace}}
\newcommand{\dbytgas}{\ensuremath{(D/T)_{\rm gas}}\xspace}
\newcommand{\cbyagas}{\ensuremath{(C/A)_{\rm gas}}\xspace}
\newcommand{\bbyagas}{\ensuremath{(B/A)_{\rm gas}}\xspace}
\newcommand{\dbytstar}{\ensuremath{(D/T)_{\rm \star}}\xspace}
\newcommand{\rcrit}{\ensuremath{R_{\rm 200,c}}\xspace}
\newcommand{\aperture}{\ensuremath{0.015\times\rcrit}\xspace}
\newcommand{\orcid}[1]{\href{https://orcid.org/#1}{\includegraphics[scale=0.25]{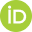}}}

\title[VESTRAL: disc galaxies at $z>5.5$]{Early disc galaxies with episodic and efficient star formation at $z>5.5$ in the VESTRAL simulations}

\author[R. Anirudh et al.]{
Ravishankar Anirudh$^{1,2}$\orcid{0000-0002-3071-3365}\thanks{E-mail: ravishankar@mpia.de},
Annalisa Pillepich$^{1}$\orcid{0000-0003-1065-9274},
Dylan Nelson$^{3,4}$\orcid{0000-0001-8421-5890},
Matthew C. Smith$^{5}$\orcid{0000-0002-9849-877X},
\newauthor\
Bipradeep Saha$^{1,2}$\orcid{0000-0002-3071-3365},
Akanksha Kapahtia$^{1}$ \orcid{0000-0003-0348-0065},
Eric Rohr$^{5}$ \orcid{0000-0002-9183-5593}, Anna de Graaff$^{1}$ \orcid{0000-0002-2380-9801}, and Ralf S. Klessen$^{3}$\orcid{0000-0002-0560-3172}\\
$^{1}$Max-Planck-Institut f{\"u}r Astronomie, K{\"o}nigstuhl 17, D-69117 Heidelberg, Germany\\
$^{2}$Fakult{\"a}t f{\"u}r Physik und Astronomie, Universit{\"a}t Heidelberg, Im Neuenheimer Feld 226, 69120 Heidelberg, Germany\\
$^3$Universit\"at Heidelberg, Zentrum f\"ur Astronomie, ITA, Albert-Ueberle-Str. 2, D-69120 Heidelberg, Germany\\
$^4$Universit\"at Heidelberg, Interdisziplin\"ares Zentrum f\"ur Wissenschaftliches Rechnen, INF 205, 69120 Heidelberg, Germany\\
$^5$Max-Planck-Institut f\"{u}r Astrophysik, Karl-Schwarzschild-Str. 1, 85741 Garching, Germany
}

\date{}
\pubyear{\the\year{}}

\begin{document}
\label{firstpage}
\pagerange{\pageref{firstpage}--\pageref{lastpage}}
\maketitle

\begin{abstract}
We present results from VESTRAL, a new suite of cosmological hydrodynamical zoom-in simulations of galaxies in the first billion years with stellar masses $M_\star=10^{5-9}\,\Msun$. The simulations model the physics of star formation with individual stars, stellar feedback, the multiphase interstellar medium, and massive black holes. Here, we showcase the emergence of galactic discs as early as $z\sim10$. We find that rotationally-supported gaseous discs do form but are relatively infrequent and typically transient, with lifetimes of less than 30 Myr. Occasionally, for more massive galaxies, gas discs are long-lived, lasting for hundreds of Myr at $z=5.5-12.5$ and sustaining high disc-to-total mass ratios of $D/T>0.75$. However, the stellar components are rarely as discy, and typically have $D/T<0.25$ across cosmic time. Gas discs appear only when stars dominate the gravitational potential, i.e., when the galaxy stellar mass is $\gtrsim$ a few $10^{6}\,\Msun$, the baryon fraction is $\gtrsim0.7$, and the stellar-to-baryon mass fraction is $\gtrsim0.8$. These discy periods are temporally correlated with gas inflows, leading to an increase in the gas fraction and, in turn, intense starbursts. The gas discs are often subsequently disrupted by clustered supernova feedback, which can temporarily quench the galaxy. Despite being infrequent, $\sim40$ per cent of the total stellar mass forms on average during discy periods, at star formation efficiencies of $<1$ to 100 per cent. Young stars are thus born in discy orbits, but drift with time, causing stellar morphologies to be less discy. Overall, our simulation results suggest the emergence of gaseous discs and complex stellar morphologies at remarkably early times in low-mass galaxies.
\end{abstract}



\section{Introduction}
\label{sec:intro}

Galaxies exhibit a wide diversity of gaseous and stellar morphologies across cosmic time. The question of how galaxies first form and subsequently evolve within the context of the $\Lambda$CDM paradigm is now accessible to both observations and numerical simulations. Theory suggests that gas in early dark matter halos cools to form the first stars and galaxies \citep{Mo_2010,Bromm_2011,Klessen_2023}. Accretion from the intergalactic medium, and the filamentary cosmic web in particular, supports the growth of structures including galactic discs by drawing on the angular momentum budget of the parent halo \citep{Doroshkevich_1970,Fall_1980,Dekel_2009}. Recent observational campaigns with the James Webb Space Telescope \citep[JWST,][]{Gardner_2023} have pushed this frontier to very high redshifts ($z\gtrsim10$), with studies suggesting rapid, early formation times for the first galaxies, potentially in tension with many earlier models \citep{Adamo_2025,Somerville_2026}. 

For instance, measurements of the ultraviolet luminosity function (UVLF) at $z\gtrsim7$ find a high abundance of UV-bright galaxies during and before the Epoch of Reionisation \citep{Finkelstein_2023,Perez-Gonzalez_2023,Harikane_2023,Donnan_2024,McLeod_2024}. A variety of physical mechanisms can help to explain these observational results, such as a top-heavy initial mass function \citep[IMF; ][]{Lu_2025,Hutter_2025,Chaikin_2026,Durrant_2026}, bursty star formation \citep{Mason_2023,Shen_2023,Lagos_2026}, high star formation efficiencies or feedback-free starbursts \citep{Dekel_2023,Somerville_2025,Andalman_2025,Shen_2026}, removal of dust by radiative feedback \citep{Mason_2023,Ferrara_2026}, top-heavy dust grain size distributions \citep{Narayanan_2026}, or alternative cosmologies \citep{Shen_2024}. Although these models successfully reproduce empirical relations such as UVLFs, their degeneracies indicate the need to make more detailed predictions of the gaseous and stellar content of high-redshift galaxies.

Facilities with spectroscopic capabilities such as the Atacama Large Millimeter Array (ALMA), the Northern Extended Millimeter Array (NOEMA), the Hubble Space Telescope (HST) and JWST are enabling comprehensive analyses of galaxy and massive black hole properties beyond $z>6$. Pioneering studies are revealing the kinematics, star formation, and structural evolution of early galaxies \citep{Stark_2016,Adamo_2025,Smit_2026}. In apparent contrast to prior findings from ground-based studies that galaxies beyond cosmic noon ($z\sim2$) are dynamically hot \citep{Foerster_Schreiber_2009,Kriek_2015,Wisnioski_2019,Price_2020}, several star-forming galaxies at $z>4$ observed by ALMA and NOEMA appear to exhibit "discy", i.e., dynamically cold \textit{gaseous} structures supported by ordered rotational motion \citep[see individual examples in][]{Smit_2018,Neeleman_2020,Rizzo_2020,Fraternali_2021}. These recent results indicate that galaxy discs may form within just 700 million years (Myr) after the Big Bang \citep{Li_2023,Rowland_2024,Scholtz_2025}. Although some early reports of discs were later identified as mergers \citep{Jones_2025}, there is growing consensus that gaseous discs could form impressively early. However, statistical studies of cold gas kinematics remain limited to massive ($\gtrsim10^9\,\Msun$) galaxies \citep[e.g.][]{Rizzo_2021,Roman-Oliveira_2023,Lee_2025b,Lelli_2026}, inhibiting a mass-complete estimation of ``disciness" at $z>6$.

For typical i.e. low-mass ($\lesssim10^9\,\Msun$) galaxies, observational studies can measure the kinematics of ionised gas in individual galaxies at $z>4$ using JWST \citep{Fujimoto_2025,deGraaff_2024}, finding significant fractions of rotation-to-dispersion motion (i.e., $v/\sigma\sim1-6$, where $v$ is the rotational velocity and $\sigma$ is the velocity dispersion). Statistical estimates of disciness in low-mass galaxies have also begun to emerge up to $z\sim8$ \citep{Danhaive_2025a}, suggesting a mild decline of $v/\sigma$ to $\approx1$ at early times. These kinematic studies across cosmic epochs and gas tracers imply that disciness strongly depends on the evolutionary state of the galaxy, and properties such as stellar mass.

Stellar morphologies of early galaxies indicate the formation of thin and thick discs at early times \citep{Ferreira_2023,Tsukui_2025}, with non-axisymmetric structures such as stellar bars forming in gas-rich discs up to $z\sim4$ \citep{Boogaard_2026}. Although spatially resolved studies of stellar dynamics are limited to galaxies at $z\lesssim2$ \citep{vandeSande_2013,Rhoades_2025,Slob_2025}, structural properties derived from photometry have proven crucial towards understanding the evolution of the baryonic matter content within galaxies. Along with the increase in measurements of gas dynamics, some of these observed systems have been interpreted as ``too-discy-too-early'' compared to predictions by large-scale cosmological simulations. However, such claims typically contrast individual, non-randomly selected galaxies with the median trends of simulated populations, which in fact span a broad range of kinematics at fixed mass and epoch \citep{Pillepich_2019,Dubois_2021}.

Further caveats apply to this picture. For example, both observational and numerical studies suggest that velocity dispersions ($\sigma$) derived from cold gas observations (traced via CO, [\ion{C}{II}] using ALMA) may be systematically lower than those of the ionised gas phase \citep[traced via H$\alpha$ or \ion{O}{III} using JWST,][]{Kretschmer_2022,Kohandel_2024,Rowland_2026}. Each gas tracer also typically spans a wide range of temperatures and densities of the multiphase interstellar medium \citep[ISM,][]{Ejdetjarn_2024,Miranda_2026} with secondary dependencies on metallicity and local radiation fields \citep{Vallini_2015,Popping_2019}. Furthermore, the lack of high spatial resolution at high-redshift renders the measurement of $\sigma$ highly uncertain \citep{Kohandel_2020,Phillips_2025,Yttergren_2025}. Beyond these observational limitations, the quality of dynamical modelling inhibits reliable recovery of galaxy properties. Tests of kinematic inferences performed using mock NIRSpec MSA data have suggested factors of $\sim1.5-2$ differences in $\sigma$ and rotational velocity $v$ when using simple thin disc models \citep{Anirudh_2026}, with the scatter in $v/\sigma$ decreasing only for more detailed analysis of mock ALMA data with tilted ring models \citep{He_2026}. Finally, large-volume simulations suggest discrepancies in disc fractions that arise simply from varying classifications based on morphologies and kinematics, or by switching apertures \citep{ForouharMoreno_2026,Bhagwat_2026}. Together, these uncertainties point towards challenges in understanding the formation and emergence of early galaxy discs, owing to the complexity of data analysis in both simulations and observations.

The morphological evolution of high-redshift galaxies is closely tied to their star formation \citep{Kennicutt_1998,Conselice_2014}. Detailed observations of low-mass galaxies at $z>6$ (as outlined above) have enabled studies of their star formation histories \citep{Looser_2025,Pirie_2025,Covelo-Paz_2026}, finding that these galaxies grow in bursts of star formation that vary on timescales of tens of millions of years \citep{Cole_2025,Navarro-Carrera_2026,Khullar_2026}. In-situ star formation likely dominates this growth in low-mass galaxies at $z\sim6-9$ (\citet{Puskas_2025}; but, see also \citet{Duan_2025}). The discovery of dense stellar systems in the early Universe provides further evidence for inside-out growth \citep{Baker_2025,Xiao_2025}. Major mergers and interactions can also impact the ``burstiness" of star formation in early galaxies at close separations \citep{Asada_2024,Duan_2026,Puskas_2026} by enabling rapid ``(mini-)quenching" \citep{Looser_2024}. These integrated and resolved studies of the early Universe have produced crucial clues on how high-redshift galaxies formed and when they might evolve into discs.

Together with these observational developments, a number of new simulations targeting the high-redshift Universe have begun to address challenges posed by JWST and ALMA observations \citep{Katz_2024,Kannan_2025,Martin-Alvarez_2026}. Recent numerical studies do in fact produce dynamically cold discs at $z>4$ \citep{Bhagwat_2024,Kohandel_2024,Kohandel_2025,vanDonkelaar_2025,Yao_2026}. The results of these simulations are due in part to improved treatments of the multiphase interstellar medium, particularly the modelling of the cold, molecular gas that forms stars. These studies have primarily targeted massive ($\gtrsim10^{9}\,\Msun$) galaxies, motivated by other theoretical and numerical work also suggesting a threshold of $\gtrsim10^9\,\Msun$ in stellar mass or $\gtrsim10^{11}\,\Msun$ in halo mass for the formation of galactic discs \citep{Feng_2015,El-Badry_2018,Clauwens_2018,Trayford_2019,Dekel_2020,Semenov_2024a,Benavides_2025}. This transition likely signifies the mass regime when early discs can survive merger-driven spin-flips \citep{Scannapieco_2009,Dekel_2020,Kretschmer_2022}, although further causes may be at play.

For instance, the transition to stable discs may arise from the virialisation of the inner circumgalactic medium that allows for a subsonic, aligned and coherently rotating accretion flow into the galaxy \citep{Garrison-Kimmel_2018,Stern_2021,Hafen_2022,Stern_2024,He_2026}. Further studies suggest that this transition may coincide with the end of bursty star formation and the settling of the star-forming gas into thin discs \citep{Ma_2017,Gurvich_2023}. More recently, \citet{Hopkins_2023} and \citet{Semenov_2026} proposed an alternative cause for disc formation, namely, the steepening of the gravitational potential \citep[see also][]{Yao_2026}. However, it is unclear whether these conditions are necessary and/or sufficient to explain the birth (and survival) of discs in the early Universe.

Finally, the formation of discs is closely related to the availability of baryons within galaxies. Hydrodynamical simulations suggest that early galaxies grow via rapid phases of bursts of star formation, characterised by ``breathing modes" regulated by stellar feedback \citep{Christensen_2016,El-Badry_2016,Hopkins_2023,Gelli_2025}. These phases manifest as compaction events in which gas is rapidly consumed in the centres of galaxies, followed by inside-out quenching \citep{Dekel_2014,Zolotov_2015,Tacchella_2016,Tacchella_2016a,McClymont_2025,Cataldi_2026}. This may further transform the potential by heating the dark matter into cores \citep{Pontzen_2012}. Stellar feedback can also preferentially remove low angular momentum gas from the inner regions of galaxies, or suppress disc instabilities, thereby promoting further disc growth \citep{Ubler_2014,Agertz_2016}. The rich diversity of physical mechanisms at play during disc formation and their subsequent impact on the growth of early galaxies form the central motivation of this work.

We study the following three broad questions: (i) Can low-mass galaxies at $z>5.5$ host dynamically cold discs?, (ii) How do their dynamics relate to bursts of star formation?, (iii) Are discy periods important for early galaxy growth? To do so, we use VESTRAL, a suite of 11 cosmological hydrodynamical zoom-in simulations in the first billion years of the Universe \citep[introduced in][]{Nelson_2026}. VESTRAL is run using novel prescriptions for star formation, feedback from individual stars, stellar winds, localised radiative feedback \citep{Smith_2026a}, amidst intermediate-mass black holes. In addition to the focus of this paper on disc galaxies, first results of the VESTRAL suite include the nature of multiphase galactic outflows (\textcolor{blue}{Smith et al. 2026}), the growth of black holes (\textcolor{blue}{Kurinchi-Vendhan et al. in prep}), the impact of supernovae on their ambient gas (\textcolor{blue}{Saha et al. in prep}), the large-scale enrichment of the intergalactic medium (\textcolor{blue}{Kapahtia et al. in prep}), the formation of stellar clusters (\textcolor{blue}{Nelson et al. in prep}), and the emergence of nuclear star clusters (\textcolor{blue}{Pillepich et al. in prep}). The rest of this paper is organised as follows: In Section~\ref{sec:methods}, we describe the simulations and our analysis methodology. We report our findings on early galactic discs in Section~\ref{sec:results}. Finally, we discuss the implications of our results and summarise our conclusions in Section~\ref{sec:discussion} and~\ref{sec:conclusions}.


\section{Methods}
\label{sec:methods}

\subsection{The VESTRAL simulations}

VESTRAL is a suite of high-redshift cosmological hydrodynamical galaxy formation simulations \citep{Nelson_2026}. Each zoom simulation is run for the first $\sim 1$\,Gyr of cosmic time, i.e., until $z=5.5$, where the main target galaxy sample spans stellar masses of about $10^5-10^9\,\Msun$ and halo masses of $10^8-10^{10}\,\Msun$. The initial conditions for the targeted zoom halos are drawn from the TNG50 simulation \citep{Pillepich_2019,Nelson_2019b} and randomly selected from mass bins that meet a light isolation criterion. The simulations are run using the moving-mesh code AREPO that solves the coupled equations of gravity and hydrodynamics in a cosmological context \citep[see][for details]{Springel_2010,Weinberger_2020}.

The VESTRAL model is designed for ultra-high-resolution studies of galaxy formation. In this work, we study simulations with baryonic mass resolutions of 3, 24 and 190 $\Msun$, labelled throughout the paper as L16, L15, and L14, respectively. The corresponding dark matter particle resolutions are 16, 130 and 1040 $\Msun$. The spatial scales probed are typically $\sim1$ parsec (pc) or better. At $z=6$, for the L16 runs, the minimum adaptive gravitational softening of gas cells is 0.03 pc, while the gravitational softenings for stars and dark matter are 0.06 and 2.6 pc, respectively. We refer the reader to \citet{Nelson_2026} for further details on numerical choices.

The physics of stars and the interstellar medium uses Imladris \citep{Smith_2026a}, with additions targeting high-redshift cosmological simulations, including massive black holes \citep[for details, see][]{Nelson_2026}. We briefly summarise key details of the models for star formation, stellar feedback, thermochemistry, and massive black holes.

\begin{itemize}
    \item \textbf{Star formation}: Gas cells with mass greater than $1/8$th of the Jeans mass $M_{\rm J}=\pi^{5/2}c_{\rm s}^3/(6G^{3/2}\rho^{1/2})$ are eligible to form stars. At a fixed efficiency of $\epsilon_{\rm SF}=1$, stars form in eligible gas cells in a free-fall time $t_{\rm ff}=(3\pi/32G\rho)^{1/2}$ such that the star formation rate SFR$=\epsilon_{\rm SF}(\rho/t_{\rm ff})$. Stars are sampled stochastically from the \citet{Kroupa_2001} initial mass function (IMF; 0.08-150 $\Msun$). At densities $n_{\rm H}>10^6\,\mathrm{cm^{-3}}$, or when the local gas cell mass exceeds twice the Jeans mass, we force prompt conversion into stars. At L15 and L16 resolutions, stars with masses above 5 \Msun and 3 \Msun respectively are represented by 'single stars', i.e., the evolution and dynamics of massive stars are tracked individually while the low-mass stars are treated as combined populations \citep[for details, see][]{Smith_2026a}.
    \item \textbf{Stellar feedback}: Supernovae (SNe) are modelled individually, such that stars that are supernova progenitors (core-collapse, pulsational pair instability or pair instability) explode as individual SN, injecting mass, metals, thermal energy and momentum into the gas. Direct thermal energy injection occurs when the Sedov-Taylor (ST) phase is resolved, which is generally the case for L16 runs (\textcolor{blue}{Saha et al. in prep}). When unresolved, we use a mechanical energy injection scheme to compensate for the missing momentum boost during the ST phase. Simultaneously, Type Ia SN and stellar winds from AGB and massive stars are also considered. Ionising radiation from massive stars is modelled with an anisotropic Str{\" o}mgren scheme, such that \HII regions extend until the ionising photon rate balances the recombination rate of the gas. Long-range far UV radiation relevant for photoelectric heating and photodissociation of H$_2$ is captured with an approximate tree-based method. We do not explicitly model dust, but adopt empirical scaling relations when needed \citep[for details, see][]{Smith_2026a,Nelson_2026}.
    \item \textbf{Thermochemistry}: Non-equilibrium primordial chemistry is based on \texttt{GRACKLE} \citep{Smith_2017}, including molecular hydrogen. We evolve a 9 species network and explicitly follow H, H$^+$, H$^-$, H$_2$, H$_2^+$, He, He$^+$, He$^{++}$, and e$^{-}$. Metal cooling is based on tabulated \texttt{CLOUDY} calculations \citep{Chatzikos_2023}, including collisional and photo-ionization processes and assuming ionization equilibrium. We adopt a spatially uniform and time-variable UV background \citep{Faucher-Giguere_2020}. Heating terms from the UVB are coupled to the gas thermochemistry on top of the dust-attenuated local radiation (ionizing, far-UV, Lyman-Werner radiation) from massive stars.
    \item \textbf{Massive black holes}: We follow the seeding, growth, dynamics, and feedback of massive black holes. In particular, we form $M_{\rm seed} = 1000$\Msun intermediate mass black holes (IMBHs) in dark matter halos that exceed a total mass of $M_{\rm halo} = 10^8$\Msun. BHs accrete smoothly from their surrounding gas according to the Bondi-Hoyle-Lyttleton model, including the relative velocity term. BH motion is explicitly resolved, and we do not e.g. spatially reposition BHs at local potential minima, as is common in lower resolution-simulations \citep{Weinberger_2017,Pillepich_2018a}. BHs merge instantaneously when they enter the local neighborhood of another BH, typically at a few to $\sim 10$s of parsec separations. BHs release feedback energy in a continuous, purely thermal mode, with an efficiency $\epsilon_{\rm r} \epsilon_{\rm f} = 0.1 \times 0.05$ \citep[for details, see][]{Nelson_2026}.
\end{itemize}

Throughout this work, we use a $\Lambda$CDM cosmology, adopting parameters consistent with the \citet{Planck_2016} results, with Hubble constant $H_0=100\,h\,\mathrm{km\,s^{-1}\,Mpc^{-1}}$ with $h=0.6774$, matter density $\Omega_{\rm m}=\Omega_{\rm DM}+\Omega_{\rm b}=0.3089$, baryonic density $\Omega_{\rm b}=0.0486$, cosmological constant $\Omega_{\Lambda}= 0.6911$, power spectrum normalization $\sigma_8=0.8159$, and spectral index $n_{\rm s}=0.9667$. All scales are in physical (not comoving) units, unless otherwise noted.

\subsection{Galaxy definitions and sample}
\label{subsec:galaxy_def_sample}

\begin{table*}
    \centering
    \begin{tabular}{ll}
    \hline
    \hline
    Definition & Description \\ \hline
    \multicolumn{1}{|c|}{Global properties} \\
    \rcrit & 3D radius within which the average matter density is 200 times the critical density of the Universe \\
    $r_\star$ & 3D stellar half-mass radius of the target halo\\
     \Mstar & Stellar mass within \aperture or of all stars bound to the galaxy according to \texttt{SUBFIND}, as specified\\
     \Mgas & Gas mass within \aperture\\
     $M_{\rm all}$ & Combined mass of gas, stars and dark matter within \aperture\\
     $M_{\rm halo}$ & Halo mass: Combined mass of gas, stars and dark matter within \rcrit\\
     $f_{\rm baryon}\equiv(\Mstar+\Mgas)/M_{\rm all}$ & Baryon fraction: Ratio of baryons (gas and stars) to the combined mass within \aperture\\
     $f_\star\equiv\Mstar/(\Mstar+\Mgas)$ & Stellar fraction: Ratio of stars to the baryonic mass (gas and stars) within \aperture\\
     $\dot{M}_{\rm in}$ & Net mass inflow rate of gas at \aperture in a shell of width 5 pc\\
     $\mathrm{\dot{E}_{SN}}$ & Average rate of energy deposited by supernovae events in the last 3 Myr within \aperture \\
     SFR$_{\rm X}$ & Star formation rate computed from stellar particles born in the last X Myr within \aperture, where X $=3,10$ \\
     $\epsilon_{\rm gal}\equiv\mathrm{SFR_{10}}/(f_{\rm b}\cdot \dot{M}_{\rm halo})$ & Galaxy star formation efficiency within \aperture as defined in Equations~\ref{eq:SFE}-\ref{eq:mdot_halo} \\
      \hline
      \multicolumn{1}{|c|}{Dynamics, kinematics and morphologies} \\
      \dbytgas & Gas disciness: Mass ratio of gas in discy orbits to total gas mass within \aperture \\
     \dbytstar & Stellar disciness: Mass ratio of stars in discy orbits to total stellar mass within \aperture \\
     \vcirc$\equiv \mathrm{max}\left[\sqrt{GM_{\rm all}(<r)/r}\right]$ & Maximum of the circular velocity profile within \aperture \\
     $V_{\rm 200,c}\equiv\sqrt{GM_{\rm halo}/\rcrit}$ & Virial velocity of the halo \\
     $\sigma_{\rm gas}$ & Mass-weighted gas velocity dispersion measured along the face-on axis of the gas within \aperture \\
     \vrot & Maximum gas rotational velocity measured tangential to the face-on axis of the gas within \aperture \\
     \cbyagas & Minor-to-major axis ratio of the gas within \aperture \\
     \bbyagas & Middle-to-major axis ratio of the gas within \aperture \\ \hline
    \end{tabular}
    \caption{Definitions and descriptions of galaxy properties used in this work. Gas and star resolution elements are in discy orbits if their circularity is larger than 0.7. We label discy those galaxies whose disc-to-total mass ratio exceeds 0.25, for the gas or stellar component separately (see Sections~\ref{subsec:galaxy_def_sample}-\ref{subsec:analysis_choices}).}
    \label{tab:definitions}
\end{table*}

\begin{table*}
    \centering
    \begin{tabular}{|c|c|c|c|c|c|}
    \hline
    \hline
    \multicolumn{1}{|c|}{Galaxy} & Resolution & $\Mstar$ [log$_{10}\,\Msun$] & $M_{\rm halo}$ [log$_{10}\,\Msun$] & Max. \dbytgas & \dbytstar \\
    hID & & $z=5.5$ & $z=5.5$ & $z=5.5-7.5$ & $z=5.5$\\ \hline
    h1958   & L14 & 8.7 & 10.1 & 0.85 & 0.14\\
    h5072   & L14 & 8.5 & 10.0 & 0.95 & 0.12\\
    h15581  & L15 & 7.5 & 9.6 & 0.79 & 0.12\\         
    h23908  & L15 & 7.7 & 9.5 & 0.95 & 0.32\\
    h31619  & L15 & 7.1 & 9.0 & 0.69 & 0.18\\
    h73172  & L15 & 7.7 & 9.1 & 0.79 & 0.10\\
    h219612 & L16 & 6.7 & 8.7 & 0.59 & 0.16\\
    h311384 & L16 & 6.4 & 8.5 & 0.35 & 0.10\\
    h446076 & L16 & 5.4 & 8.2 & 0.09 & 0.02\\
    h539722 & L16 & 5.6 & 8.4 & 0.13 & 0.07\\
    h844537 & L16 & 4.9 & 8.0 & 0.0  & 0.0\\ \hline
    \end{tabular}
    \caption{\textbf{Sample of VESTRAL galaxies used in this work.} We focus exclusively on the central, main galaxy of each target halo (whose zoom simulation ID is taken as galaxy ID). Resolutions used here are L14, L15, and L16, corresponding to baryonic mass resolutions of 190, 24, and 3 $\Msun$, respectively. \Mstar is the stellar mass of the galaxy (all gravitationally bound according to \texttt{SUBFIND}). \dbytgas is the maximum disc-to-total mass ratio of gas at $z=5.5-7.5$ (i.e. in the last $\sim$350 Myr of the simulations) whereas \dbytstar is the disc-to-total mass ratio of stars at $z=5.5$ -- both are measured within the fiducial aperture of \aperture (see Section~\ref{subsec:analysis_choices}).}
    \label{tab:sample}
\end{table*}

We select the galaxy at the centre of the target zoom halo of each VESTRAL simulation at $z=5.5$ and follow its evolution back in time using \texttt{SubLink} merger trees \citep{Rodriguez-Gomez_2015}. Throughout this paper, we refer to these galaxies by ``h[ID]", where [ID] is the target halo ID from TNG50 (and the name of the simulation). We compute all galaxy properties using the gas, stars, and dark matter belonging to the parent halo; these are described in Table~\ref{tab:definitions}. We use the highest-resolution simulation available (complete to $z = 5.5$ at the time of publication) for each halo. The resulting sample of eleven (central) galaxies,\footnote{Note that numerous additional galaxies exist in the VESTRAL zooms, i.e. $\sim 40$ central galaxies with $M_\star > 10^4$\Msun at $z=5.5$ \citep[see][]{Nelson_2026}, and the sample we adopt for analysis herein is not meant to be complete.} and an overview of their properties, are listed in Table~\ref{tab:sample}, in descending order of halo mass ($M_{\rm halo}$) at $z=5.5$. We focus throughout on the redshift range $z=5.5-12.5$, even though simulation data is also available at higher redshifts. Importantly, we analyse the 253 snapshots at $z \le 12.5$ independently to capture the full temporal evolution of each galaxy, rather than relying solely on the final snapshot of the simulation. The upper limit of $z=12.5$ captures most star formation (see \textcolor{blue}{Saha et al. in prep} for the time of the first star formation) and initial galaxy growth (see \textcolor{blue}{Pillepich et al. in prep.} for time of nuclear star cluster birth).

\subsection{Analysis choices for measuring disciness}
\label{subsec:analysis_choices}

\begin{figure*}
  \centering
  \includegraphics[width=0.98\textwidth]{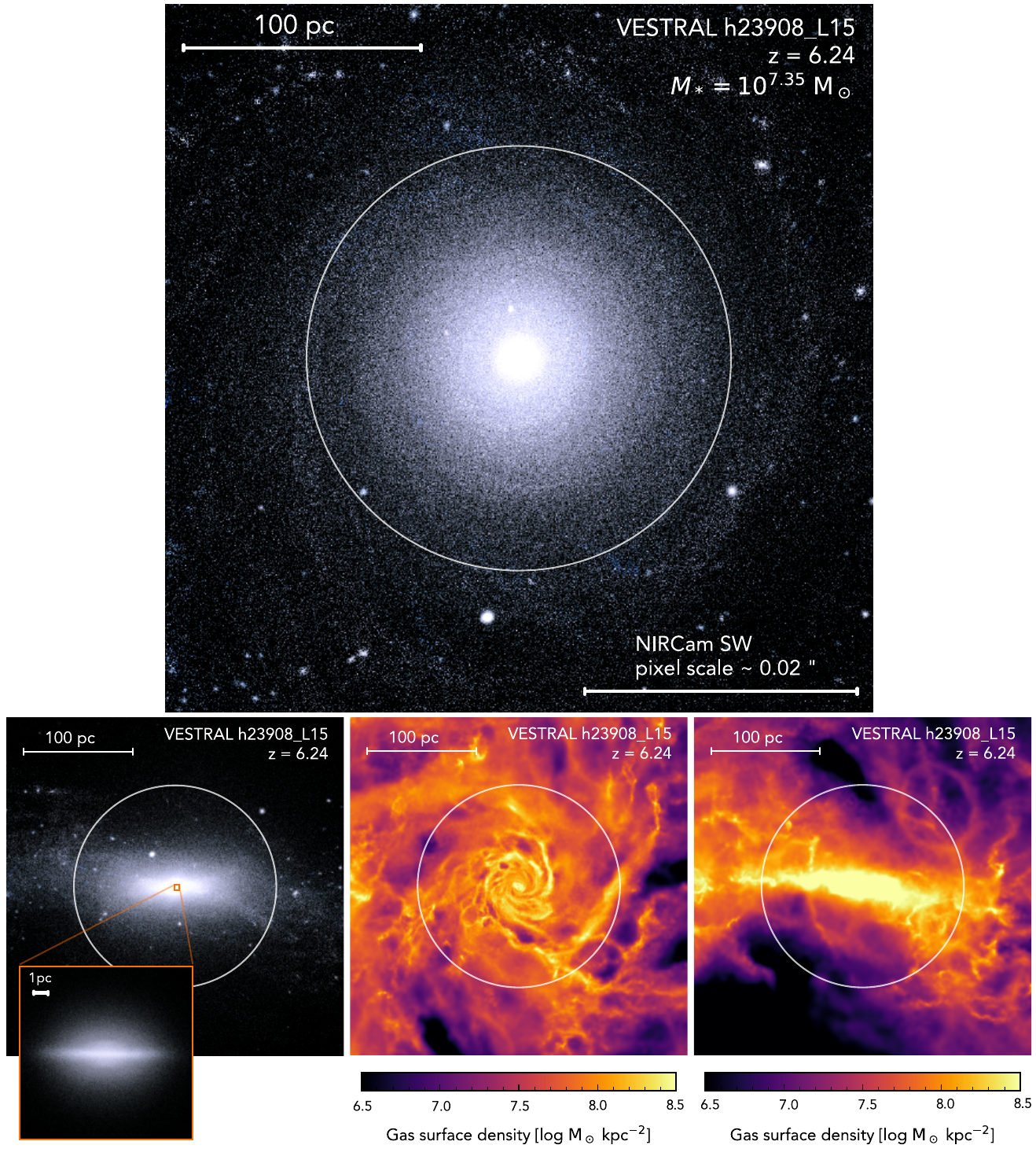}
  \caption{\textbf{Visualization of a rotationally supported, disc galaxy at high-redshift in VESTRAL.} The top panel shows a composite 3-band stellar light image oriented face-on, where bluer colors tracer younger stars. A large population of compact star clusters is visible. The panels below show edge-on view of stars (lower left), where the younger stars are particularly discy, as well as the same two views for gas column density (lower right). The extent of these four images is the same, $300$ pc across. The white circles represent the aperture for measures of disciness (\aperture). The galaxy exhibits spiral-like features in both gas and stars, as well as cavities in the interstellar medium created by supernova feedback. While the inner gaseous disc closely traces the stars, the more extended gas, beyond our aperture, rapidly flares and becomes misaligned with the inner stellar body. Finally, the orange inset shows a 100x zoom in view of the central few parsecs of this galaxy, where a compact, nuclear stellar disc-type structure is present.}
  \label{fig:intro_figure}
\end{figure*}

First, we define the centre of the galaxy to be the average position of the top 0.1 per cent most gravitationally-bound dark matter particles in each {\sc SUBFIND} \citep{Springel_2001} object. Rather than the usual choice of the single most bound particle/cell, our definition is more robust during merger periods and, in general, during times where there is no clear stellar centre. This is frequent during the early growth of our high-redshift galaxies.

We adopt a fiducial aperture of \aperture within which all galaxy properties are measured. This is characteristic of the typical stellar extent of our galaxies \citep[see also][]{Kravtsov_2013}, and we compare it to the gas and stellar half-mass radii in Appendix~\ref{sec:size_appendix}. We favour an aperture based on the halo size, as it is less susceptible to short-term variability than the baryonic sizes. Using this aperture, we define face-on (and likewise edge-on) directions for the gas and stars separately at each snapshot, using the resultant angular momentum unit vector for each component. 

We measure the orbital circularity parameter for gas and stars, $\epsilon=j_z/j_{\rm circ}(E)$ \citep{van_den_Bosch_1999,Abadi_2003}. Here, $j_z$ is the z-component of the specific angular momentum, i.e., the component along the face-on vector. $j_{\rm circ}$ is the specific angular momentum of a corotating circular orbit with the same binding energy $E$ as the respective gas/star, i.e., $j_{\rm circ}(E)$ is the maximum value of $j_z$ possible for a circular orbit \citep{Genel_2015}. We define gas and stars as belonging to the disc component if they have $\epsilon>0.7$ \citep{Scannapieco_2009,Sotillo-Ramos_2022}. To avoid complications arising from multiple components \citep{Sotillo-Ramos_2022}, we neglect the contribution of bulge or halo gas/stars. By summing the corresponding particle/cell masses, we compute the disc-to-total mass fraction $D/T\equiv M_{\rm disc}/M_{\rm total}$, for gas and stars separately, for any given galaxy at any given time. We discuss the impact of measuring gas $D/T$ within a larger aperture in Section.~\ref{sec:size_appendix}.

The disc-to-total mass fraction is our primary metric for the degree of disciness, i.e., the amount of rotational support in galaxies. Motivated by visual inspection of the moment-0 and moment-1 maps of our simulated galaxies, we classify galaxies with a disc-to-total mass ratio of $D/T>0.25$ as discy, while systems with $D/T<0.25$ are labelled non-discy. Unless otherwise specified, throughout this work by ``gas" we mean all galaxy gas, irrespective of temperature or phase. For the current analysis, we prefer our rather theory-space measurement of disciness, as it is less susceptible to issues such as projection and orientation. As a result, our values cannot be directly compared with observational data, for which more robust forward-modelling mocks are useful \citep{Phillips_2025,He_2026,Anirudh_2026,Bhagwat_2026}. We intend to explore direct comparisons of kinematic properties with observations in future work, and discuss challenges to this theory-space definition in Section~\ref{subsec:kin_def_challenge}.


\section{Results}
\label{sec:results}

\begin{figure}
    \centering
    \includegraphics[width=0.48\textwidth]{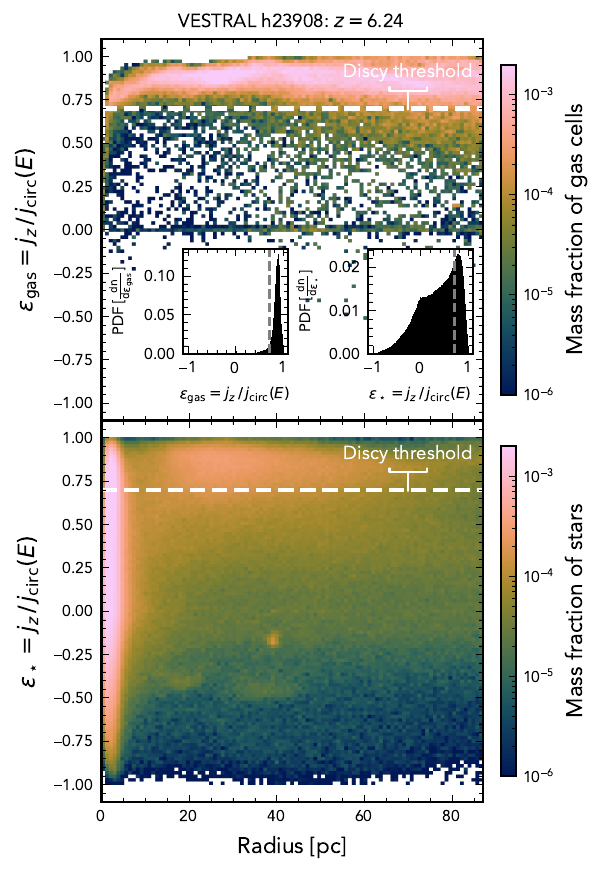}
    \caption{\textbf{Radial profile of orbital circularities of gas and stars for an exanple VESTRAL galaxy.} We show 2D histograms of $\epsilon_{\rm gas}$ and $\epsilon_\star$ as a function of galactocentric radius, extending to \aperture. The galaxy is the same as in Figure~\ref{fig:intro_figure}. The mass fraction of gas cells and stars are shown in the colour bars. Our definition for discy orbits is indicated by the horizontal dashed lines in the main panels and vertical dashed lines in the inset panels. The insets (top panel) depict the marginalised distributions of circularity, showing that this example has a strong, extended gas disc with a narrow peak at $\epsilon_{\rm gas} \sim 1$, while the stars are more centrally concentrated and comprise a significant discy population in addition to a spheroidal component at $\epsilon_\star \sim 0$.}
    \label{fig:epsilon_profile}
\end{figure}

In this work, we are interested in characterising the emergence of galactic discs in VESTRAL galaxies at $z>5.5$. We provide connections between these discs and bursts of star formation in the early Universe. In doing so, we quantify the relevance of these discs to the growth of high-redshift galaxies. We begin by describing the outcomes of the VESTRAL simulations.

\subsection{Instances of gaseous and stellar galactic discs at $z>5.5$}

Visual inspection of the gaseous and stellar content of simulated VESTRAL galaxies shows that many exhibit periods of disc-like morphology. Further, rotationally supported structures can occur at impressively high redshifts.

Figure~\ref{fig:intro_figure} visualizes one example (h23908), chosen as a notable example of an extended disc, in both its gas and stars (see following Sections for further characteristics). We depict colour composite stellar light images\footnote{These images are indicative of the rest-frame optical light across stellar ages, without dust attenuation or nebular emission \citep[see also][]{Nelson_2026}.} in face-on (top panel) and corresponding edge-on views (lower left). The same views of gas surface density are shown in the lower-right panels. All maps are 300\,pc across, and the white circles denote our fiducial aperture of \aperture. In the main panel, the 0.02$^{\prime\prime}$ pixel scale is indicative of typical short-wavelength imaging scales probed with JWST NIRCam \citep{Eisenstein_2023}.

This galaxy at $z=6.2$ has a stellar mass of $M_\star = 10^{7.35}$\Msun, and its gas disc-to-total mass ratio $\dbytgas=0.94$ indicates a high degree of rotational support. Furthermore, the $D/T$ of the stars\dbytstar is $0.29$. Such a large fraction of gas (and to a lesser degree, stars) residing in a disc-like geometry, especially at this early cosmic epoch and low galaxy stellar mass, is remarkable! Earlier numerical work has largely focused on discs in more massive galaxies at similar epochs or at lower redshift. At the same time, observational evidence has only now begun to probe such galaxies at $z\gtrsim6$ (see Section~\ref{sec:intro} for an overview).

Figure~\ref{fig:epsilon_profile} shows the orbital circularity of gas and stars as a function of galactocentric radius up to $\aperture$ for the same galaxy h23908 as in Figure~\ref{fig:intro_figure} at the same redshift of $z=6.24$. The inset figures in the top panel indicate the distributions of circularity within \aperture. The sharp peak at $\epsilon_{\rm gas}>0.7$ affirms that the gas is largely discy. Gas with $\epsilon_{\rm gas}\leq0$ likely corresponds to dense gas with low angular momentum or inflows incoherent with the galaxy's orientation. In contrast, the wide distribution of $\epsilon_\star$ implies a large portion of stellar orbits that are non-discy, but are rather spheroidal or even counter-rotating. The disc stars with $\epsilon_\star>0.7$ values are clearly seen at small distances ($<20$ pc), while the gas disc extends out to several tens of pc. Our simulations thus map the formation and evolution of stars in very cold orbits.

\begin{figure*}
\includegraphics[width=0.95\textwidth]{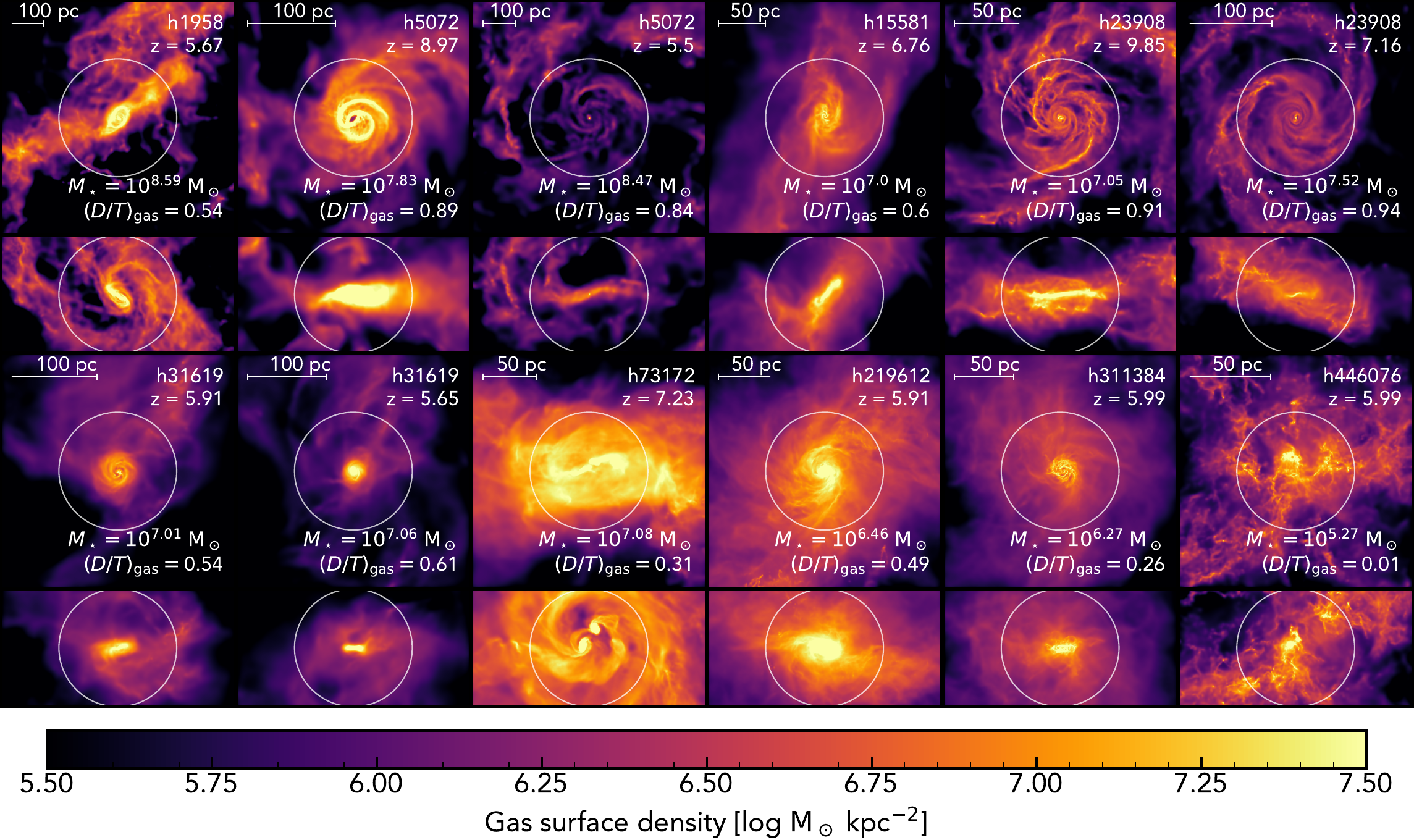}
    \caption{\textbf{Collage of projected gas surface density maps} for a selection of VESTRAL disc galaxies in face-on (upper) and edge-on (lower) projections. The extent of the image is twice the aperture for measuring disciness (\aperture; indicated as a white circle), with a physical scale for reference annotated at the top left of each panel. The halo ID, redshift, stellar mass (of all bound stars), and gas disc-to-total mass ratio for each galaxy (panel) are indicated on the top right and bottom right. Gas discs appear at a broad range of redshifts and galaxy stellar masses.}
    \label{fig:discy_map_collage_gas}
\end{figure*}

\begin{figure*}
\includegraphics[width=0.95\textwidth]{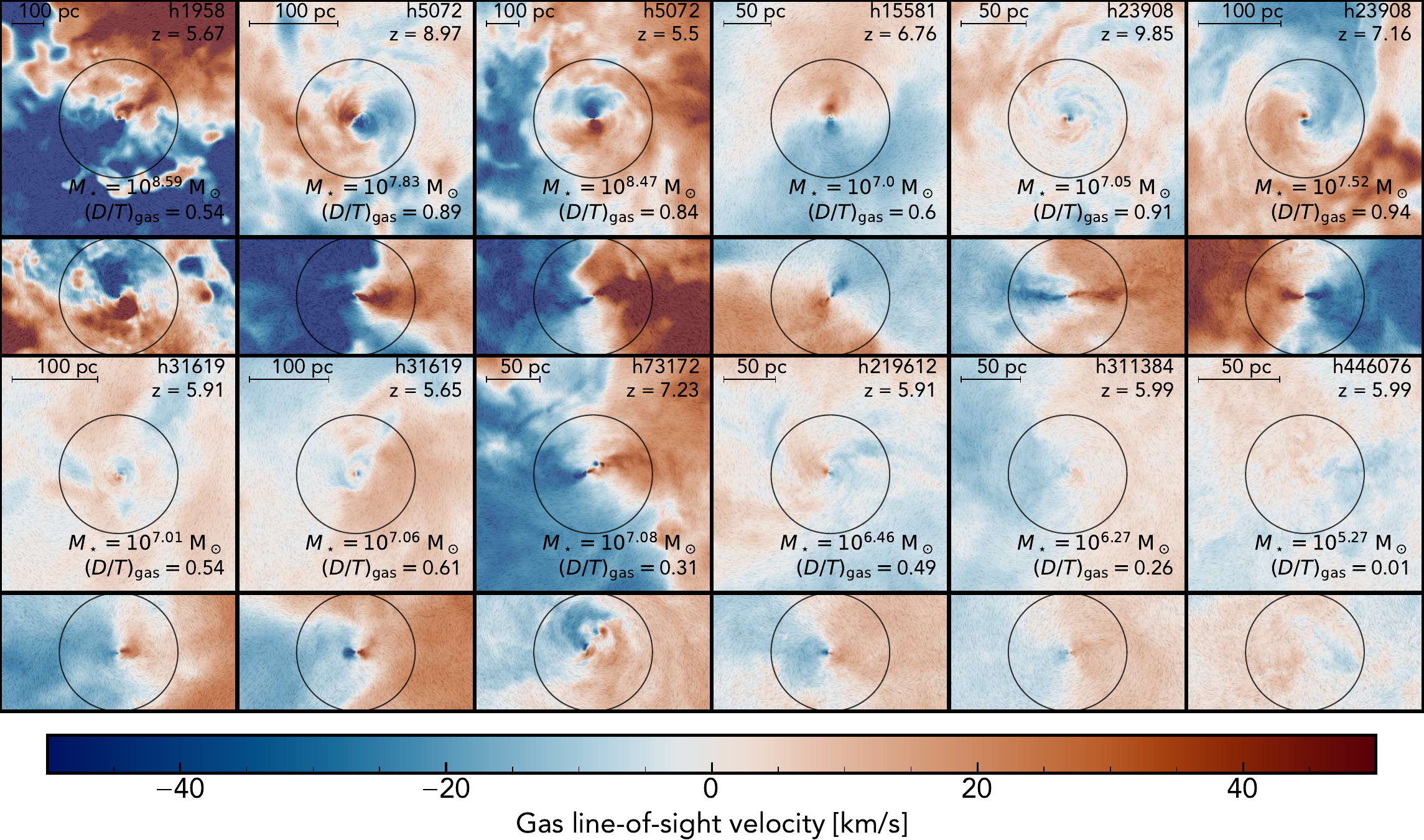}
    \caption{\textbf{Collage of mass-weighted gas line-of-sight velocity maps} for VESTRAL galaxies in face-on and edge-on projections (identical to those of Figure~\ref{fig:discy_map_collage_gas}). The black streamlines represent in-plane gas flows. The velocity structures clearly highlight the presence of gas discs amidst kinematic complexity at large scales.}
    \label{fig:discy_map_collage_gasvel}
\end{figure*}

\begin{figure*}
\includegraphics[width=0.95\textwidth]{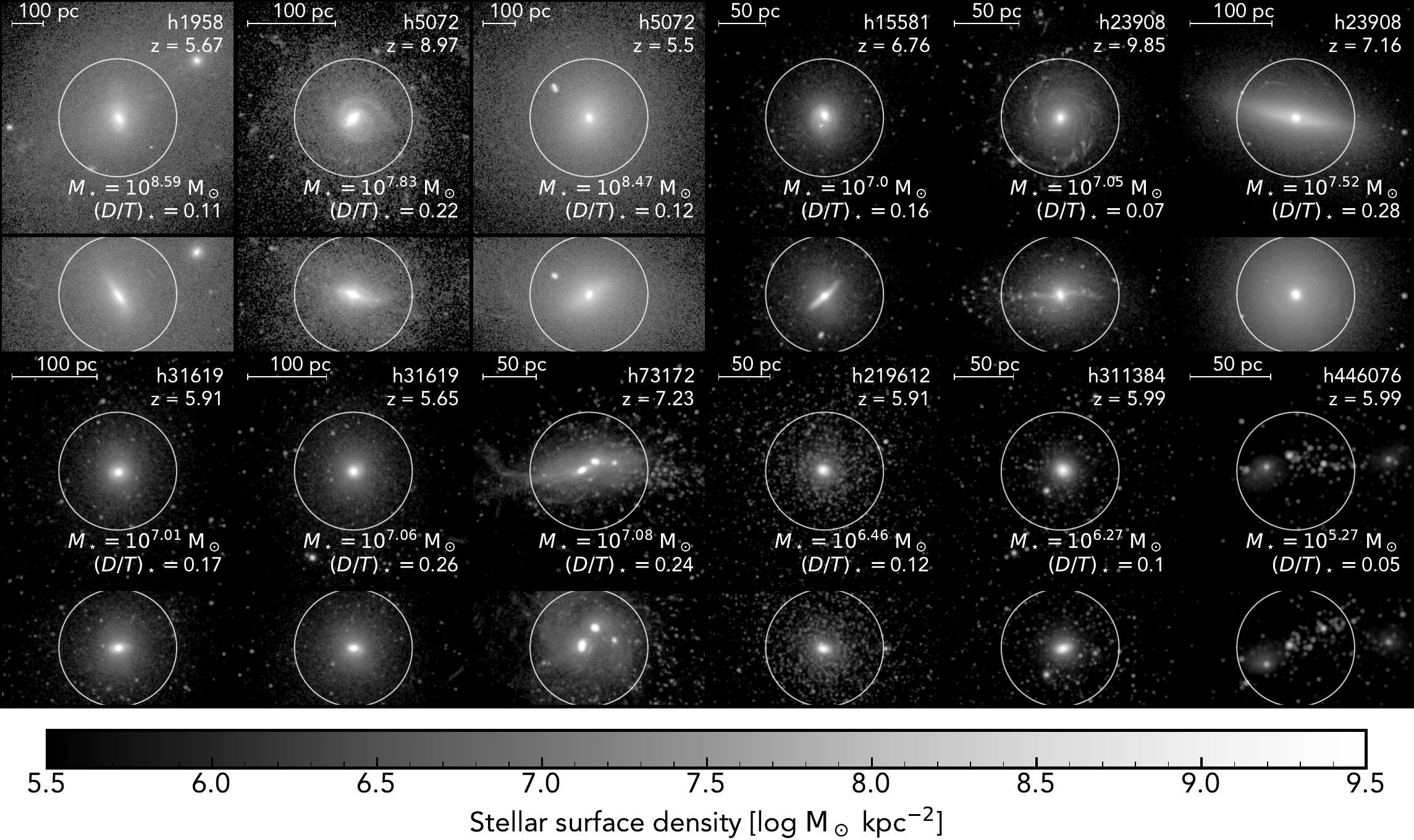}
    \caption{\textbf{Collage of projected stellar surface density maps} of the same VESTRAL disc galaxies of Figure~\ref{fig:discy_map_collage_gas}, in face-on (upper) and edge-on (lower) projections according to the resultant angular momentum of the gas. The annotation on the bottom right of each panel now shows the disc-to-total mass ratio of stars. The stellar structures of these galaxies are less discy than the gas, and have diverse morphologies.}
    \label{fig:discy_map_collage_stars}
\end{figure*}

We present further examples of VESTRAL galaxies visually selected based on their discy gas morphology in Figures~\ref{fig:discy_map_collage_gas}--\ref{fig:discy_map_collage_stars}. In particular, we showcase face-on and edge-on maps of gas surface densities, mass-weighted gas line-of-sight velocities, and stellar surface densities at a variety of epochs. The extents of these gaseous discs are small, $\mathrm{10s-100s}$ of parsecs, often with spiral arm-like features. The stellar structures of these galaxies exhibit a variety of features, such as spirals, discs, and nuclear star clusters (\textcolor{blue}{Pillepich et al. in prep}), as well as spheroids, and mergers, akin to the diversity observed with JWST at high-redshift \citep{Ferreira_2023,Baker_2025,Tsukui_2025}.

The gas is typically more discy than the stars (see $D/T$ annotations of Figures.~\ref{fig:discy_map_collage_gas}--\ref{fig:discy_map_collage_stars}). It can retain rotational support about a different axis than the stellar body (top-right panels) due to varying accretion angles from the early, turbulent circumgalactic medium (CGM). The kinematic axes (face-on vector) can often be misaligned compared to the morphological major axes of the gaseous component of VESTRAL galaxies. These misalignments due to gas accretion cause the face-on and edge-on axes to tilt away from the visually identified major axes (see, e.g., the top left panels). Some disc structures also exist amidst mergers (h73172). On the other hand, some galaxies, such as h446076 (bottom right panel), show no coherent morphology or velocity structure.

\subsection{Transient and long-lived gas discs}
\label{subsec:transient_disc}

\begin{figure*}
  \centering
  \includegraphics[width=\textwidth]{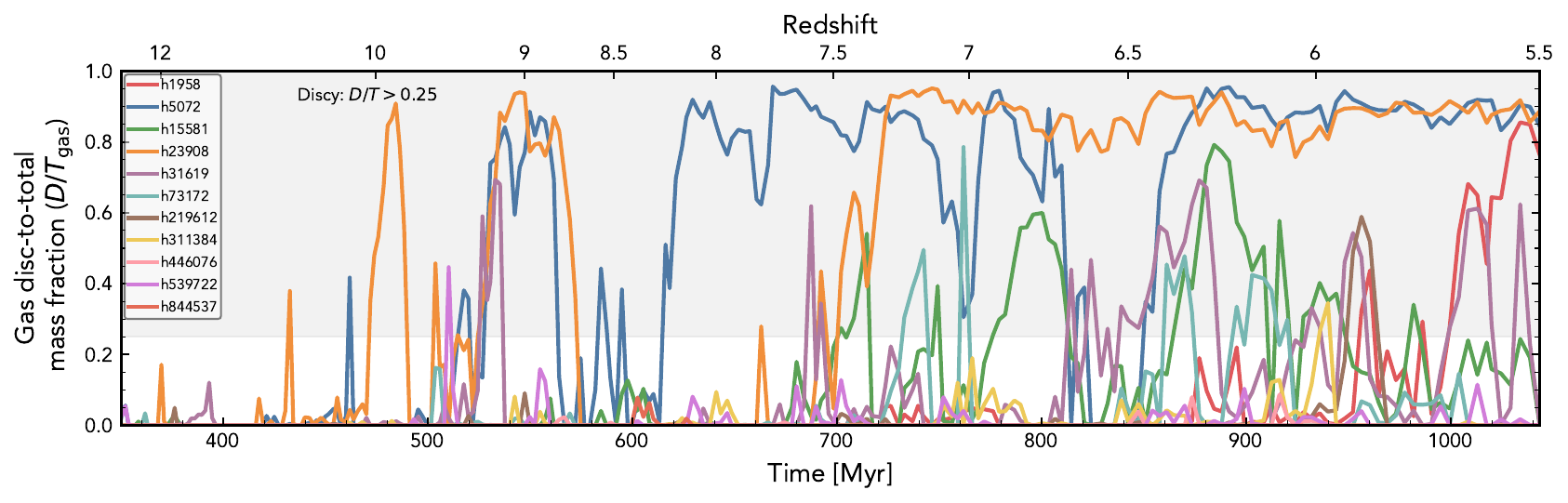}
  \includegraphics[width=\textwidth]{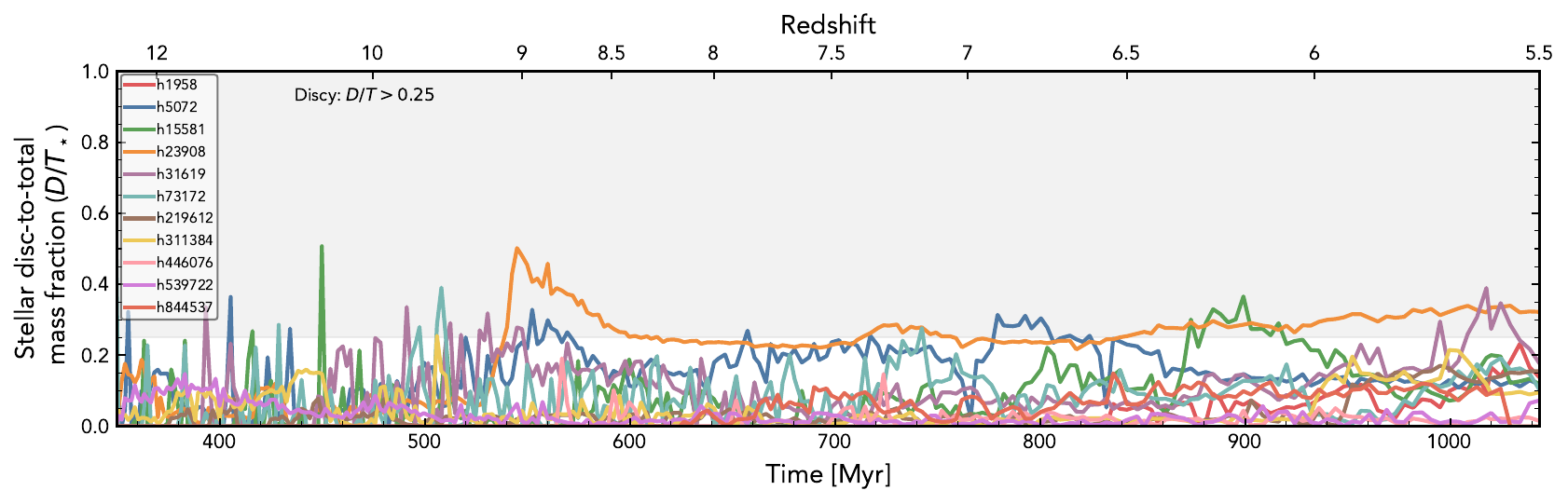}
  \caption{\textbf{Time evolution of rotational support for all VESTRAL galaxies of this study:} gas and stellar disc-to-total mass fractions ($D/T$) as a function of time. Each coloured line represents a target galaxy followed back in time (see legend, ordered approximately in decreasing halo mass). The shaded grey region indicates our definition of a disc-like structure. The gaseous and stellar components of VESTRAL galaxies are discy in transient phases of their evolution, with the gas typically being more discy.}
  \label{fig:kinematics_evolution}
\end{figure*}

\begin{figure}
    \centering
    \includegraphics[width=0.35\textwidth]{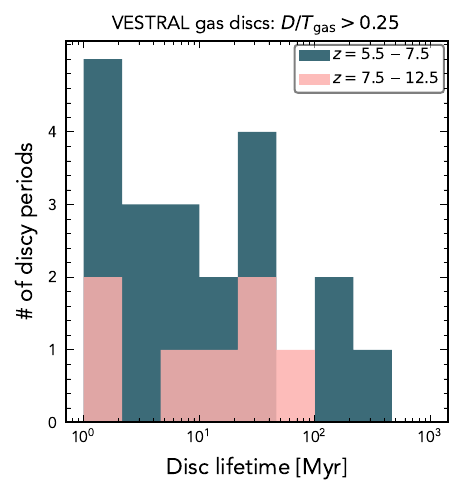}
    \caption{\textbf{Distribution of gas disc lifetimes for VESTRAL galaxies} in two different epochs: $z=5.5-7.5$ in blue and $z=7.5-12.5$ in pink. Most gas discs survive for $<100$ Myr.}
    \label{fig:disc_lifetimes}
\end{figure}

We quantify the emergence of discs in VESTRAL galaxies between $z=12.5$ and $z=5.5$. Figure~\ref{fig:kinematics_evolution} shows the time evolution of disc-to-total mass ratios of gas and stars for galaxies in our sample in the top and bottom panels, respectively. Gas discs appear as early as $z\sim10$ and disappear rapidly, and are more frequent or less transient for higher-mass halos. For example, two galaxies (h5072 and h23908) have long-lived gas discs, as seen by the continuous values of $\dbytgas>0.75$ at $z\lesssim7$. Interestingly, galaxy h15581 encounters discy periods less frequently than h23908, despite having a similar stellar mass and halo mass (see Table~\ref{tab:sample}). The three lowest-mass galaxies in our sample (h446076, h539722, h844537) never form a disc (see Appendix~\ref{sec:size_appendix} for similar results when measuring within a larger aperture).

Stellar discs are rare in VESTRAL, with the galaxy-wide stellar \dbytstar typically much less than our fiducial threshold of 0.25. However, three galaxies (h5072, h15581, h31619) do form stellar discs for tens of Myr, while a long-lived stellar disc forms at $z\sim9$ in one galaxy (h23908). We caution, however, that the values of \dbytgas and \dbytstar for low stellar masses at early times (i.e., $<10^6\,\Msun$ during $z=5.5-12.5$, for all galaxies except h1958, h5072, and h23908) may reflect bulk rotations of merging systems rather than ordered rotation within a single, virialised galaxy. We defer a discussion of the stellar disciness to Section~\ref{subsec:disciness_star}.

In Figure~\ref{fig:disc_lifetimes}, we analyse the distribution of lifetimes of gas discs for VESTRAL galaxies in two different epochs, before and after $z=7.5$ \citep[$\sim50$ Myr after the redshift-dependent UV background rises sharply; see][]{Nelson_2026}. We define disc lifetimes to be continuous time periods when $\dbytgas>0.25$. Discs form more frequently at $z=5.5-7.5$ than at earlier times. Most strikingly, there are three long-lived discy periods ($>100$ Myr), corresponding to larger mass galaxies in our sample (h5072 and h23908). However, most discy periods last for less than $\sim30$ Myr, which is on the order of the star formation burstiness timescales in other simulations at stellar masses $<10^8\,\Msun$ \citep{Pallottini_2023,McClymont_2025a}. We defer an explicit comparison of the exact star formation timescales with those of other numerical studies to future work.

\begin{figure*}
    \includegraphics[width=\textwidth]{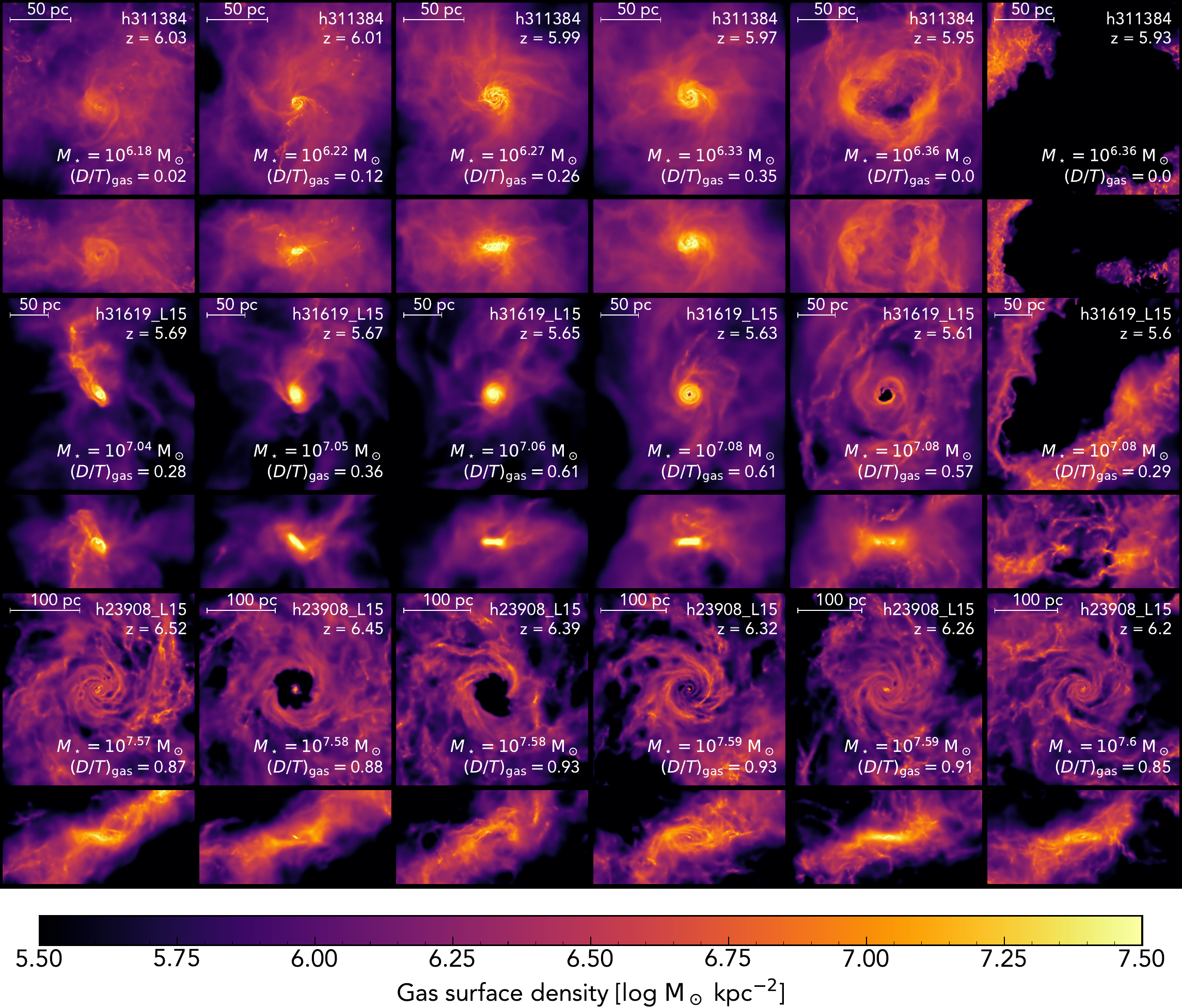}
    \caption{\textbf{Time sequence of transient and long-lived gas discs}. Each row represents the time evolution in face-on and edge-on projections of gas surface densities of an example VESTRAL galaxy, across tens of Myr. The halo ID, redshift, stellar mass (of all bound stars) and gas disc-to-total mass ratio are annotated on the top right and bottom right of each panel. The top two panels (h311384 and h31619) show discs being disrupted inside out, plausibly by supernovae ejecting gas from the centre to the outskirts (see text). The bottom panel shows a case when feedback does not completely destroy the disc.}
    \label{fig:discy_map_sequence}
\end{figure*}

The short lifetimes and transience of gas discs in VESTRAL appear to be primarily due to secular processes (such as stellar feedback). In Figure~\ref{fig:discy_map_sequence}, we present the time evolution of projected gas surface densities for three VESTRAL galaxies (h311384, h31619, h23908) during discy periods ($\dbytgas>0.25$) lasting 20-50 Myr (one row per galaxy). In the first two examples (h311384 and h31619), a disc with high gas surface density forms briefly, followed by gas evacuation from the centre of the galaxy. In the third case, however, gas is ejected only from the centre of the galaxy, while the outer regions retain a high degree of disciness. This galaxy (h23908) is identical to the example in Figure~\ref{fig:intro_figure}, and forms a disc multiple times across its history, including a long-lived ($>100$ Myr) discy period.

When and where the baryons within the centre of a dark matter halo can form a disc clearly depends on the properties of the available gas. We therefore proceed to characterise the potential role of global galaxy properties in setting the emergence of discs. 

\subsection{Global galaxy properties and dynamics}

We correlate gas disciness with other global properties of the galaxy population across our simulation suite, by considering all 11 galaxies of Table~\ref{tab:sample} at all available times in $z=5.5-12.5$. 

\begin{figure*}
    \includegraphics[width=\textwidth]{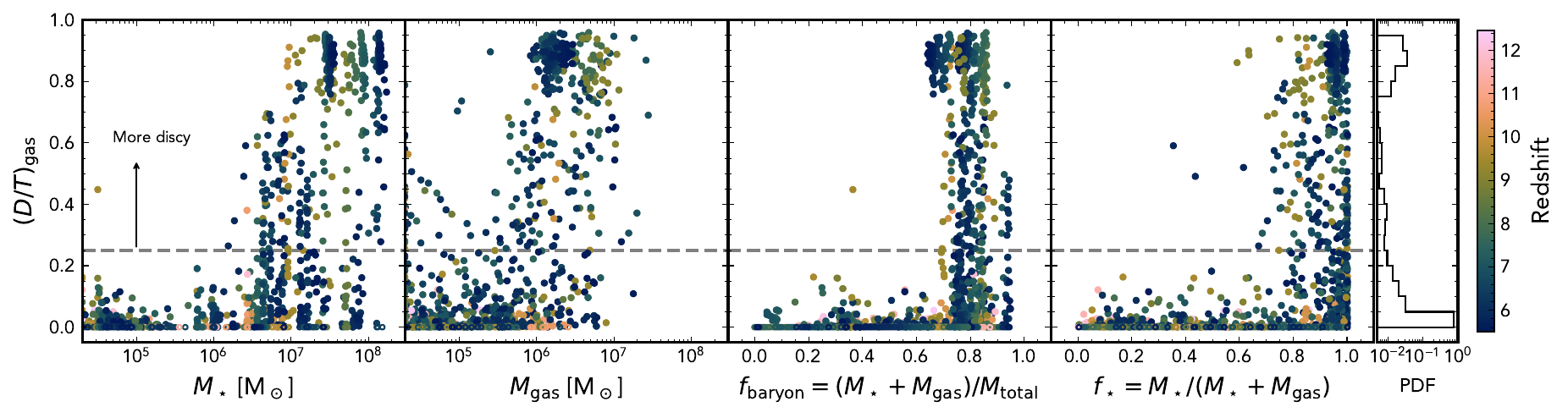}
    \caption{\textbf{Trends of VESTRAL dynamical properties.} From left to right, we show \dbytgas versus galaxy stellar mass $\Mstar$, gas mass $\Mgas$, baryon fraction $f_{\rm baryon}$ and stellar-to-baryon fraction $f_\star$, sampling all our galaxies at all available snapshots from $z=5.5$ to $z=12.5$. The points (one per galaxy per snapshot) are colour-coded by redshift, with empty circles for \dbytgas$=0$: instances of very low gas circularity are clearly a majority, as quantified by the rightmost histogram. All quantities are measured within \aperture. Discs appear above a stellar mass of a few $\sim10^6\,\Msun$, baryon fraction of $\sim0.7$, and stellar fraction of $\sim0.8$.}
    \label{fig:dbyt_vs_galprop}
\end{figure*}

In Figure~\ref{fig:dbyt_vs_galprop}, we illustrate the gas disc-to-total mass ratio \dbytgas as a function of stellar mass ($M_\star$), gas mass ($M_{\rm gas}$), baryon fraction ($f_{\rm baryon}$), and stellar fraction ($f_\star$) -- see Table~\ref{tab:definitions} for definitions. Each marker corresponds to values of instantaneous galaxy properties separated in time by $\sim3$ Myr, colour coded by redshift from $z=5.5-12.5$. Due to the high time cadence, the points cluster at fixed galaxy property, i.e., have similar values at nearby redshifts. The probability distribution function of \dbytgas is shown in the rightmost panel, indicating that, in most instances, galaxies are not discy. Rather, discs appear roughly an order of magnitude less frequently than non-discy cases.

Gas discs emerge when galaxies have $\Mstar\gtrsim3-4\times10^6\,\Msun$, $f_{\rm baryon}\gtrsim0.7$, and $f_\star>0.8$, as seen by the sharp appearance of high \dbytgas values at these stellar masses, baryon and stellar fractions. However, \dbytgas can range from $0.25$ to $1.0$ even at these large values of $\Mstar,\,f_{\rm baryon},\,f_\star$, implying that the degree of disciness may be set by further properties such as the orientation of gas inflows. Discs also appear at a wide range of gas masses, even as low as $10^4\,\Msun$ (see Appendix~\ref{sec:size_appendix} for an assessment of these results when measuring within a larger aperture).

Together, these trends establish conditions that are generally necessary, but not sufficient, for disc formation (and survival) in VESTRAL galaxies. Namely, discs \textit{can form} once baryons, particularly stars, dominate the inner gravitational potential of the galaxy, consistent with recent numerical studies of disc formation \citep{Hopkins_2023,Semenov_2026,Yao_2026}. We do not make direct comparisons with observational results at these epochs and at low stellar masses, as our fiducial aperture of \aperture is $\lesssim100$ pc, likely much smaller than the rest-frame optical emission-line sizes reported in recent studies \citep{deGraaff_2024,Danhaive_2025a}. Furthermore, given our small sample size, we cannot comment on whether global galaxy properties determine the exact values of \dbytgas, i.e., what causes the gas to be more or less discy. We note, nevertheless, that the highest degree of disciness appears for the galaxies with the highest stellar masses.

The use of multiphase ISM physics combined with sub-parsec numerical resolution allows us to capture the formation of discs at low stellar masses and early cosmic times. We predict that even dwarf galaxies may exhibit (transient or long-lived, $\sim1-300$ Myr) discy morphologies, extending previous expectations for when discs can form in early galaxies \citep{Pillepich_2019,Semenov_2024a,Benavides_2025}. Given the short disc lifetimes (Figure~\ref{fig:disc_lifetimes}), our results largely agree conceptually with a stellar mass threshold for disc survival, which previous works placed at stellar masses of $\sim10^9\,\Msun$ \citep{Dekel_2020}. However, VESTRAL provides evidence of transient and long-lived discs at stellar masses far below this threshold, highlighting that gas discs may persist for tens to hundreds of Myr, regardless of their stability to external perturbations.

These periods have important implications for the growth of the stellar components of galaxies, as well as massive black holes hosted in their centres (\textcolor{blue}{Kurinchi-Vendhan et al. in prep}, \textcolor{blue}{Jacob et al. in prep}). We defer an analysis of disc stability in VESTRAL galaxies to future work. In summary, we link disc formation to the galaxy's stellar content. Galaxies are more likely to have gaseous discs for larger stellar masses, and when the baryon and stellar fractions are high.

\subsection{The cycle of disciness, star-formation and gas expulsion via supernovae}
\label{subsec:cycle_disc}

In Section~\ref{subsec:transient_disc}, we presented visual descriptions of disc formation and subsequent disruption. This is driven by stellar feedback, as we now discuss. 

\begin{figure*}
    \includegraphics[width=\textwidth]{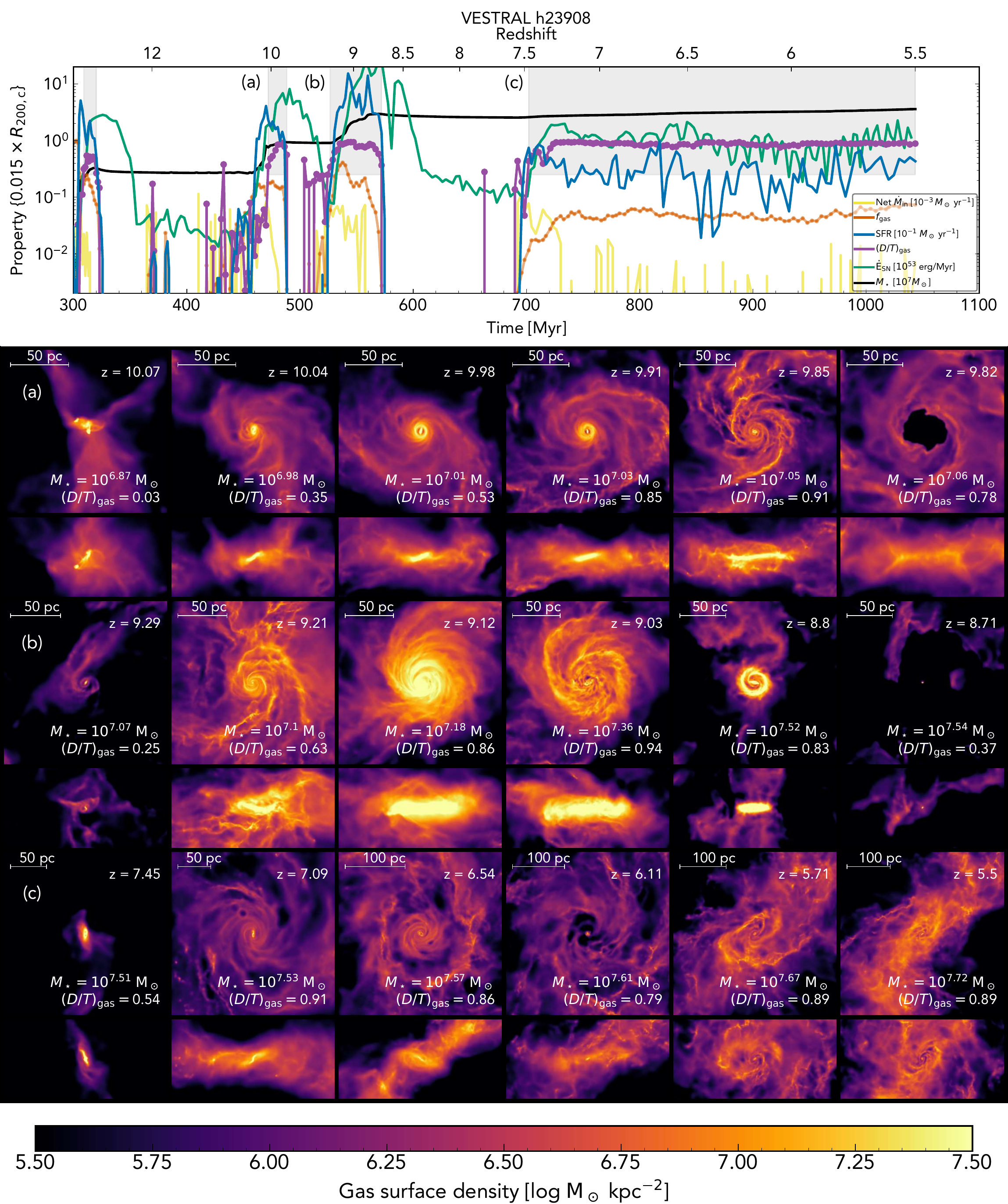}
    \caption{\textbf{Time evolution of galaxy properties} for the example VESTRAL galaxy h23908. Top: Mass inflow rate $\dot{M}_{\rm in}$, gas fraction $f_{\rm gas}$, star formation rate in the last 3 Myr, gas disciness $\dbytgas$, supernovae energy rate, and stellar mass as a function of time. Each property is measured within \aperture, and scaled for comparison as specified in the legend. Discy periods, $\dbytgas>0.25$, are indicated as shaded grey regions. Bottom: Sequential maps of projected gas surface densities before, during, and after the three highlighted discy periods -- labels (a), (b) and (c). A gaseous disc forms during bursts of star formation, and may be disrupted by stellar feedback (a and b) or survive (c). The time evolution of other example VESTRAL galaxies are shown in Figure~\ref{fig:all_kin_galprop_evolution}.}
    \label{fig:kin_galprop_evolution}
\end{figure*}

We illustrate the sequence of events for a prototypical galaxy (h23908, same as Figure~\ref{fig:intro_figure}) in Figure~\ref{fig:kin_galprop_evolution}, where we show its evolution for various properties on the top panel: namely, the mass inflow rate ($M_{\rm in}$) in yellow, gas fraction ($f_{\rm gas}$) in orange, star formation rate in the last 3 Myr (SFR$_3$) in blue, gas disc-to-total mass ratio (\dbytgas) in purple, rate of energy deposited by supernovae ($\mathrm{\dot{E}_{SN}}$) in green, and stellar mass ($\Mstar$) in black. We refer the reader to Table~\ref{tab:definitions} for the definition of these properties. In the bottom three panels, we show face-on and edge-on maps of the gas surface density at three different discy periods, as highlighted in grey in the top panel. The redshift, stellar mass, and gas disciness (\dbytgas) are indicated on the top right and bottom right of each map.

We find that the evolution of galaxy disciness and dynamics is closely linked to bursts of star formation and compaction events. We describe the chronology of events in Figure~\ref{fig:kin_galprop_evolution} as follows. Inflowing gas approaches the centre of the halo, causing the formation of the first population of stars (see yellow, blue and orange). Star formation continues in a rotationally supported discy structure due to a significant increase in gas fraction (see purple, blue, and orange), fuelled by inflows from large scales. An intense starburst occurs with a visibly discretised jump in \Mstar (see black line), occasionally related to a galaxy compaction event \citep[decrease in stellar size, not shown here but see][for a discussion]{Nelson_2026}. In the first two periods (panels in rows a and b), after tens of Myr, clustered (\textcolor{blue}{Saha et al. in prep}), overlapping supernovae disrupt the disc and expel gas out of the galaxy (see green and drop in purple), producing fast, energy-loaded outflows (\textcolor{blue}{Saha et al. in prep}, \textcolor{blue}{Smith et al. 2026}). In contrast, in the third period (panels of row c), the supernovae create voids in the ISM and a large suppression of gas in the central region, but do not destroy the gas disc, leading to continued star formation and disc survival.

Thus, when $f_{\rm gas}$ is high (but also $\Mstar$, see Figure~\ref{fig:dbyt_vs_galprop}), \dbytgas and SFR are also high, until SNe feedback can destroy the ability to retain gas in the galaxy. The example shown here (galaxy h23908) grows by factors of 1.5, 3.0, and 1.6 in stellar mass during these periods, from the start of disc formation (i.e., $\dbytgas>0.25$) to the end of the event (disc disruption or survival). This cycle of gas inflow, intense star formation, gas disc formation, and disruption (or, in some cases, survival) recurs throughout the galaxy's (secular) evolution. We confirmed similar behaviour of galaxy growth cycles across nearly all halos, and illustrate further examples of the time evolution of VESTRAL galaxy properties in Appendix~\ref{sec:all_timeseries}.

We thus find a close correspondence between starbursts in dwarf galaxies and the gas disciness, as suggested by observations at later epochs \citep{Danhaive_2025b}. While the breathing mode of gas consumption and disruption in the early Universe has been studied extensively using simulations \citep{El-Badry_2016, McClymont_2025}, we report here on the rapid formation of disc galaxies \textit{during} bursts of star formation in cosmological simulations.

\subsection{The importance of discy periods}

Discs generally appear when there is a substantial presence of gas in the galaxy, which sustains star formation and aids galaxy growth. Here we quantify the importance of bursting, discy periods for the stellar growth of galaxies. 

\begin{figure}
    \centering
    \includegraphics[width=0.47\textwidth]{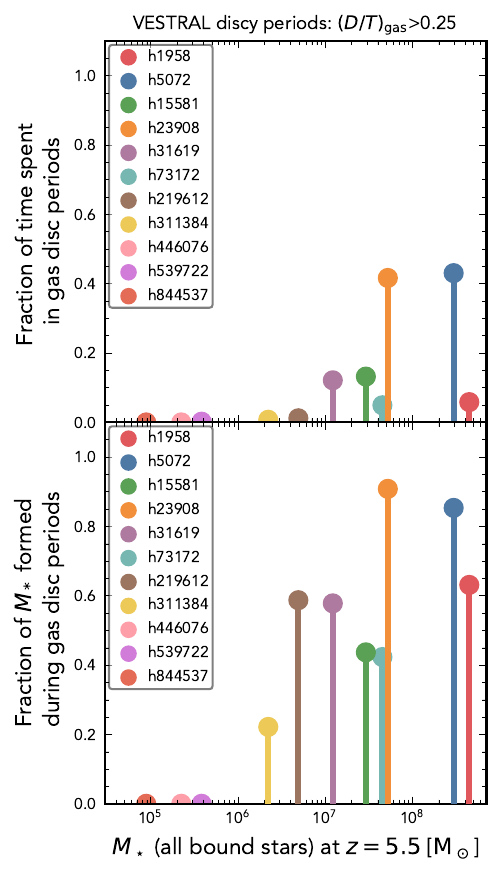}
    \caption{\textbf{Frequency of gas disciness in relation to the fraction of stellar mass produced in discy periods.} \textit{Top:} Fraction of time spent in a gas disc period (i.e. when $\dbytgas>0.25$). \textit{Bottom:} Ratio of stellar mass formed during discy periods to the final stellar mass at $z=5.5$. The shared x-axis represents the mass of all bound stars in the galaxy at $z=5.5$. The colours indicate the galaxy ID. A large fraction of stellar mass forms when the gas is discy, despite these periods being infrequent.}
    \label{fig:gasdisc_freq}
\end{figure}

In Figure~\ref{fig:gasdisc_freq}, we plot, as a function of final galaxy stellar mass, the duty cycle (or frequency) of discy periods ($\dbytgas>0.25$) and the fraction of stars that formed in such periods for all VESTRAL galaxies in our sample between $z=5.5$ and $z=12.5$. We find that the fractional time spent in discy periods is low, less than 10 per cent for all VESTRAL galaxies except h23908 and h5072 (which have long-lived discs; see Section~\ref{subsec:transient_disc}) and h15581 and h31619, which are discy for about 12-13 per cent of the time. In striking contrast, these galaxies form on average $\gtrsim40$ per cent of their stellar mass during discy periods, with some systems forming up to $80-90$ per cent of their mass during these starbursts. Most interestingly, two galaxies (h219612 and h311384) spend $<5$ per cent of cosmic time as discs but form $\sim20-60$ per cent of their stellar mass in these periods. Despite their transient and infrequent nature, gas discs play a dramatic role in the episodic growth of these early dwarf galaxies.

In this analysis, we have neglected the impact of mergers and interaction-led events that may also contribute (on top of or along with disciness) to rapid stellar mass growth, as suggested by observations \citep{Asada_2026}. We explore the effects of mergers and their relation to discy periods in future work (\textcolor{blue}{Rohr et al. in prep}).

\section{Discussion}
\label{sec:discussion}

Our analyses of VESTRAL galaxies and their histories reveal a close correspondence between gaseous discs and episodic bursts of star formation. Moreover, the stellar components of galaxies in our sample are generally not discy but rather exhibit diverse morphologies, such as compact spheroids or irregulars \citep{Nelson_2026}. Such an early emergence of mature galaxy morphologies (especially in the gas) implies rapid galaxy growth at $z>5.5$, in line with recent observational studies of high-redshift galaxy formation with JWST and ALMA \citep{Adamo_2025,Smit_2026}. We now discuss the physical phenomena driving such early growth.

\subsection{Efficient star formation in gas discs at $z>5.5$}

As a large fraction of stellar mass growth in our simulated galaxies occurs during discy periods (see Figure~\ref{fig:gasdisc_freq}), it is prudent to investigate more closely the efficiency of star formation in VESTRAL galaxies during these periods. Namely, we compute the galaxy-scale (or global) instantaneous star formation efficiency, $\epsilon_{\rm gal}$ \citep[see for e.g.][]{Behroozi_2013}, as:
\begin{equation}
    \epsilon_{\rm gal}=\mathrm{SFR_{10}}/(f_{\rm b}\cdot \dot{M}_{\rm halo}),
    \label{eq:SFE}
\end{equation}
where SFR$_{\rm 10}$ is the star formation rate in the last 10 Myr, $f_{\rm b}=\Omega_{\rm b}/\Omega_{\rm m}\simeq0.16$, and $\dot{M}_{\rm halo}$ is the halo accretion rate, which includes dark matter, gas and stars. Based on cosmological simulations, \citet{Dekel_2013} evaluated the halo mass and redshift-dependent mean halo accretion rate $\dot{M}_{\rm halo}$ in the Einstein-de Sitter regime as
\begin{equation}
    \frac{\dot{M}_{\rm halo}}{M_{\rm halo}}=0.03\,\mathrm{Gyr^{-1}}\left(\frac{M_{\rm halo}}{10^{12}\,\Msun}\right)^{0.14}\,(1+z)^{5/2}.
    \label{eq:mdot_halo}
\end{equation}
The accretion rate $\dot{M}_{\rm halo}$ above includes all matter, but is also related to the baryonic accretion rate $\dot{M}_{\rm b}$ via the cosmic baryon fraction as $\dot{M_{\rm b}}=f_{\rm b}\dot{M}_{\rm halo}$ \citep{Dekel_2013,Dekel_2023}. We then use this halo accretion rate parametrisation to evaluate the instantaneous star formation efficiency \citep[e.g.,][]{Behroozi_2013,Mason_2023,Andalman_2025}. Such estimates have been used to argue for a ``feedback-free" regime of star formation at high-redshift in slightly more massive halos \citep[$\gtrsim10^{11}\,\Msun$ in halo mass;][]{Dekel_2023} at $z\sim10$. We stress that the point of our exercise is not to evaluate $\epsilon_{\rm gal}$ most precisely, but to provide maximal estimates of it for low-mass halos ($<10^{10}\,\Msun$) as in our galaxy sample. A more accurate analysis would require assessing the net baryonic accretion rate by accounting for inflows/outflows in the halo \citep[e.g.][]{Nelson_2015}, which is beyond the scope of this work (see \textcolor{blue}{Smith et al. 2026}).

\begin{figure}
    \centering
    \includegraphics[width=0.47\textwidth]{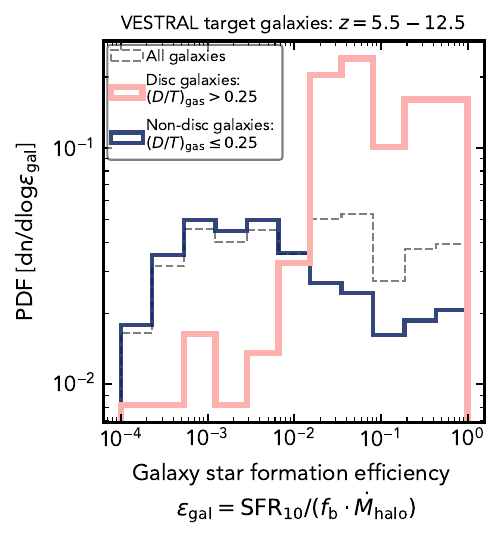}
    \caption{\textbf{Elevated galaxy-wide efficiency of star formation in discy periods. } We show normalised probability distribution functions of the galaxy-scale star formation efficiency as defined in Eq.~\ref{eq:SFE}. The full galaxy set sampled across cosmic times -- discy periods (i.e., $\dbytgas>0.25$), and non-discy periods are shown in grey, pink, and blue, respectively. Disc galaxies are more likely to have highly efficient star formation, up to $\epsilon_{\rm gal}=1$.}
    \label{fig:SFE_hist}
\end{figure}

In Figure~\ref{fig:SFE_hist}, we plot the histogram of galaxy star formation efficiency, splitting our sample into disc galaxies with $\dbytgas>0.25$, non-disc galaxies, and all galaxies in pink, blue, and grey, respectively. Interestingly, all three subsamples present cases with very high star formation efficiencies, i.e., $\epsilon_{\rm gal}\sim1$ \citep[see also][for high star formation efficiencies]{Nelson_2026}. Such highly efficient star formation is more likely during discy periods, as indicated by the increase in pink PDF for $\epsilon_{\rm gal}\gtrsim0.01$, although this is neither a necessary nor sufficient condition. Indeed, large $\epsilon_{\rm gal}$ values may occur also when the gas is not discy (e.g., due to mergers). Furthermore, the star formation efficiency can be low ($\epsilon_{\rm gal}\lesssim0.01$) even during discy periods. 

The temporal connection between discy periods and star formation efficiency suggests that the rapid growth of galaxies in the early Universe may be closely related to morphological evolution. We speculate that the strong cooling at early cosmic times leads to the presence of cold, dense gas that retains angular momentum, forming discy morphologies that (temporarily) resist disruption by radiative and mechanical stellar feedback. Owing to their increased gas fraction, these discy periods with $\dbytgas>0.25$ host gas at high densities ($>10^3$ cm$^{-3}$) and short free-fall times ($\lesssim$Myr), causing efficient stellar mass growth, i.e., with an $\epsilon_{\rm gal}\sim1$.

We caution, however, that these are transient phenomena. Most of the galaxy's lifetime is spent in periods of low ($\epsilon_{\rm gal}\lesssim0.1$) or zero star formation efficiency (when $\rm{SFR}=0$, shown as the minimum $\epsilon_{\rm gal}$ in Figure~\ref{fig:SFE_hist}). The variation in global $\epsilon_{\rm gal}$ hints at a possible contribution of bursts of star formation in low-mass galaxies to the UV luminosity function at both the faint and bright magnitudes \citep[see Introduction; and][]{Shen_2023,Mason_2023,Endsley_2025,Gelli_2026}.

We do not directly explore here the relationship between the high global star formation efficiency, the spatial distribution of the gas or young stars, and UV radiation. Future work can connect ISM-scale formation efficiency with gas geometry, and provide direct comparisons between forward-modelled UV luminosities and observational estimates at $z\gtrsim6$.

\subsection{Bursts of star formation and disruption of galaxy discs}

\begin{figure*}
    \centering
    \includegraphics[width=\textwidth]{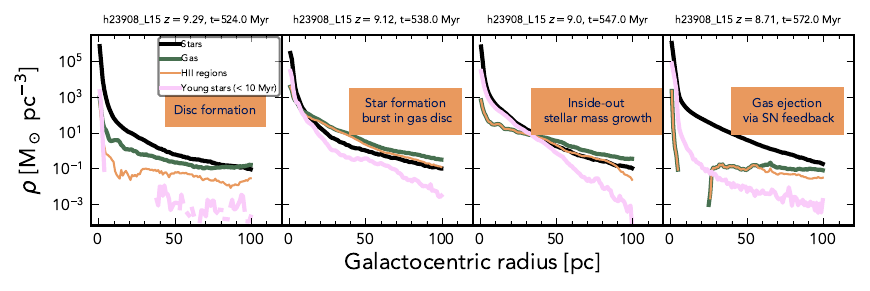}
    \caption{\textbf{Time evolution of baryonic matter density profiles:} 3D matter density of stars (black), gas (green), HII regions (orange), and young stars (pink) as a function of galactocentric radius for a VESTRAL galaxy (h23908, corresponding to (b) of Figure~\ref{fig:kin_galprop_evolution}) at $z\sim9$. Qualitative descriptions of the sequence of events are annotated within orange boxes. This galaxy forms a gas disc with a burst of star formation, grows by nearly a factor of three in stellar mass, and is subsequently quenched inside out by feedback from supernovae.}
    \label{fig:insideout_sf}
\end{figure*}

In Section~\ref{subsec:cycle_disc}, we elucidated the recurring cycle of disc formation and destruction during episodes of intense star formation (see Figure~\ref{fig:kin_galprop_evolution}). We expand on the time evolution of this process. Figure~\ref{fig:insideout_sf} depicts the time evolution of resolved matter density profiles $\rho(r)$ in linear bins of galactocentric radius for the VESTRAL galaxy h23908 at $z\sim9$, as shown earlier in panel (b) of Figure~\ref{fig:kin_galprop_evolution}. In particular, we focus on the radial profiles of stars, gas, HII regions (photoionised gas) and young stars ($<10$ Myr). We present only one example but describe the process of galaxy disc growth in general terms, inspired by the plots.

Gas cools to form stars in the nuclear region of the galaxy. A rotationally supported gas disc then forms due to the high central concentration (first panel of Figure~\ref{fig:insideout_sf}), with star formation proceeding in cold, dense gas. Young (massive) stars in the disc rapidly photoionise their surroundings via pre-supernova radiative feedback, forming large regions of ionised gas i.e. \HII regions (second panel). A large fraction of the gas in the galaxy is in this state, whose thermal pressure further supports the disc. Inflowing material causes the stellar component of the galaxy to grow from inside out via star formation at the outer parts of the disc (second and third panel). After a few to several Myr, the disc is (typically) destroyed by overlapping supernovae in the nuclear region that eject gas from the galaxy, causing inside-out quenching (right panel). The hot gas from supernovae carries most of the energy, pushing cold gas outwards to produce mass-loaded outflows (\textcolor{blue}{Smith et al. 2026}). Meanwhile, the combined shock front from clustered supernovae causes low-$j$ gas to be transported radially (\textcolor{blue}{Saha et al. in prep}) and boost its angular momentum \citep[see][for earlier numerical results on this topic]{Ubler_2014}.

Our simulations achieve a high ($\sim$pc-scale) spatial resolution, capable of resolving this evolution of supernovae, capturing their effects on multiphase gas, and probing the structural evolution of early galaxy discs. We note, however, that feedback from SNe may not be the sole cause for disc disruption, as mergers and radiative processes may also inhibit disc formation and possibly lead to temporary quenching of star formation \citep{Dekel_2020,Attard_2026}. The growth of a massive black hole and subsequent AGN activity could also play a role (\textcolor{blue}{Jacob et al. in prep}).

This pattern of VESTRAL gas discs forming concurrently with bursts of star formation emphasises a crucial aspect of gas morphology for the early growth of low-mass galaxies ($\lesssim 10^9\Msun$ in stars). Recent observational studies \citep{Looser_2025,Cole_2025,Endsley_2025,Perry_2025,Covelo-Paz_2026,Khullar_2026,Looser_2026} have found numerous instances of low-mass galaxies with bursty star formation and ``mini-quenching" or temporary quenching. However, their spatially resolved properties, such as gas morphologies, remain unclear \citep[see][for a description of the sizes of bursty galaxies]{Baker_2026}. Our results with the VESTRAL simulations address this crucial gap theoretically, highlighting the early onset of inside-out growth and (temporary) quenching in low-mass galaxies with episodic star formation, in agreement with preliminary evidence from observational studies \citep{Baker_2025,Borgohain_2026}. However, not every VESTRAL galaxy grows through discy periods (see, for example, h219612 in Figure~\ref{fig:all_kin_galprop_evolution}), owing to the diversity of halo growth via accretion and mergers. Moreover, the low number of simulated galaxies in our sample renders a statistical comparison with observations tenuous. Observational constraints on the rapid birth and morphologies of low-mass galaxies at $z\gtrsim6$ will thus require deep imaging and spectroscopy, which are currently achievable for only a few sources \citep{Rinaldi_2026,Hu_2026}.

\subsection{The disciness of stars}
\label{subsec:disciness_star}

\begin{figure}
    \centering
    \includegraphics[width=0.5\textwidth]{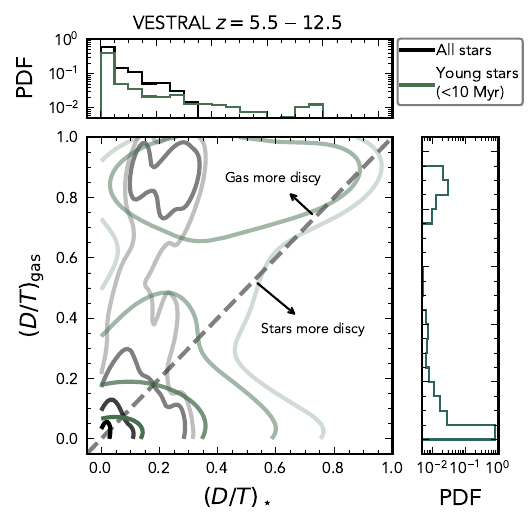}
    \caption{\textbf{Comparison of gas and stellar disc-to-total mass fractions}: 2-dimensional contours of the disciness of galaxies in the gas, \dbytgas, and in the stars, \dbytstar, for all stars in black and young stars ($<10$ Myr) in green. Darker to lighter shades indicate the 50th, 84th and 95th percentile values respectively. The 1:1 line is shown as a dashed grey line. The normalised histograms of the gas and stellar disciness are plotted on either side of the large panel. Young stars are born discy, while older stars exhibit dynamically heat up over time into spheroidal configurations.}
    \label{fig:gas_dbyt_vs_star_dbyt}
\end{figure}

In Section~\ref{subsec:transient_disc}, we showed that the disc-to-total mass ratios of VESTRAL galaxies are lower for the stellar component than for the gaseous component. Earlier numerical studies of low to Milky Way-mass galaxies at $z=0$ have shown that stars typically form in discy orbits \citep{Agertz_2021,Pillepich_2024} and are dynamically heated over time via feedback and interactions \citep{El-Badry_2016,Garrison-Kimmel_2018}. In Figure~\ref{fig:gas_dbyt_vs_star_dbyt}, we compare the distributions of the disciness of the gas to that of the stars for galaxies in our sample from $z=5.5-12.5$. Specifically, we compute 2D contours of \dbytgas and \dbytstar for stars of all ages and stars younger than 10 Myr (i.e., the ratio of young stars in discy orbits and all young stars) in black and green, respectively (see definitions in Table~\ref{tab:definitions}). We also show the 1-dimensional probability distribution functions of each property on either side of the contours panel. 

According to VESTRAL, whereas the \dbytstar rarely crosses 0.25 for the full stellar component, young stars exhibit levels of disciness similar to that of the gas, as evidenced by a tail in the histograms and contours towards large $D/T$. However, a larger fraction of gas mass is in discy orbits than for the young stars, particularly for $D/T>0.5$, highlighting the short timescales at which the stars dynamically decouple from the gas. Our results support changes in stellar orbits over the course of their lifetimes \citep{Zhang_2026}. Although born in cold orbits, stars are likely dynamically heated by rapid potential fluctuations due to star-formation burstiness, mergers, or gas inflows \citep{Maxwell_2012,El-Badry_2018a}.

Another important cause of the smaller stellar disciness is that the orientation of the angular momentum of inflowing gas varies over a galaxy's lifetime. Even in the absence of dynamical processes, stars formed at different cosmic times may not coherently follow the galaxy's total angular momentum. Such variations over time cause several generations of stars to be dynamically incoherent and to form non-discy structures. In contrast, if the angular momentum of accreted gas is coherent relative to the galaxy's total angular momentum, stars may form more discy structures \citep[see, e.g.,][]{He_2026}. Finally, stars may also dynamically heat up due to baryons sloshing around the dark matter potential \citep{Bland-Hawthorn_2025}, especially for large baryon fractions. We defer a detailed analysis of the evolution of stellar orbits and the various causes of their apparent dynamical heating to future work.

Instead, here, we report the formation of transient and long-lived gaseous discs alongside complex stellar structures in galaxies with stellar masses as low as a few $10^6\Msun$ and $z>5.5$, far below the mass threshold for the survival of gas discs advocated in previous works \citep[e.g.][]{Dekel_2020}. Such transient periods of high gas disciness offer an interesting and testable prediction for the stellar morphologies of low-mass starbursts at high redshift, namely, the temporary presence of young stellar discs amid gas consumption and removal. Given the low gas-phase metallicity ($\mathrm{log_{10}\,Z/\Zsun}<-0.5$) of our galaxies, the dust masses are likely low \citep{Remy-Ruyer_2014}, with minimal attenuation. Our results predict the possibility of identifying early stellar discs when targeting the youngest (bluest) stars in bursting systems. Further observational studies of bursty star formation will probe the morphological evolution of low-mass galaxies at $z\gtrsim6$ \citep[e.g.][]{Baker_2026,Borgohain_2026}, providing crucial constraints to galaxy formation models.

\subsection{Challenges to defining disciness}
\label{subsec:kin_def_challenge}

\begin{figure*}
    \centering
    \includegraphics[width=0.75\textwidth]{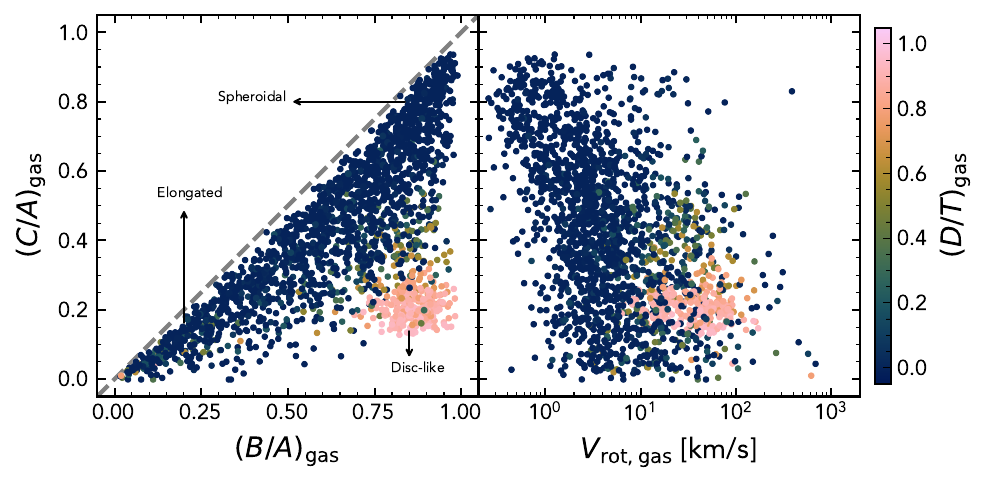}
    \includegraphics[width=0.95\textwidth]{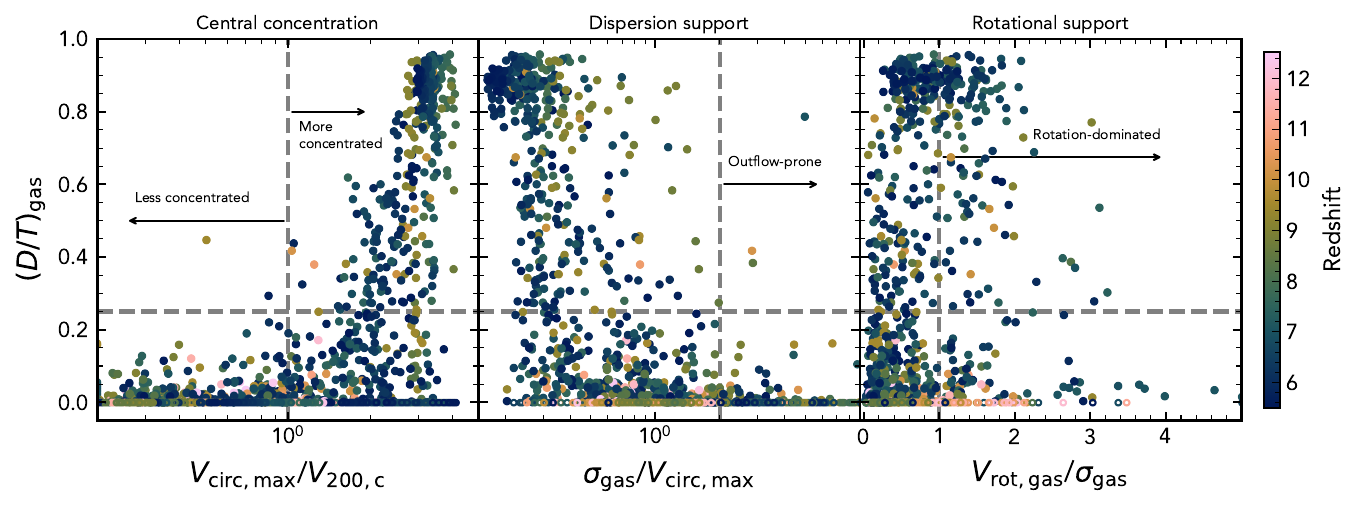}
    \caption{\textbf{Gas-based disciness of galaxies in various metrics.} Each marker represents an instance from the VESTRAL target galaxy sample, colour coded by \dbytgas (top row) or redshift (bottom row). In particular, in the top, we connect our fiducial measure of disciness, \dbytgas, to gas axis ratios and rotational velocities. In the bottom, we show disc-to-total mass ratio (\dbytgas) versus dynamical properties such as central concentration, dispersion support, and rotational support of the gas. Disciness as classified using \dbytgas closely corresponds to morphological and mass concentration-derived classifications, but not necessarily to their kinematic properties.}
    \label{fig:kin_metrics}
\end{figure*}

Throughout this work, we used the disc-to-total mass ratio ($D/T$) to measure the disciness of both the gaseous and stellar components of our simulated galaxies. However, the disciness of gas in high-redshift galaxies is often classified in terms of kinematic properties such as rotation velocity $\vrot$ and velocity dispersion $\sigmagas$ \citep{Pillepich_2019,Kohandel_2024}. Several other metrics are also used in the literature to characterise gas discs, such as minor-to-major and middle-to-major axis ratios (\cbyagas and \bbyagas), central concentration of the potential ($\vcirc/V_{\rm vir}$, see Table~\ref{tab:definitions}), and measures of ordered-to-turbulent motions ($\sigmagas/\vcirc$ and $\vbysigma$). 

Figure~\ref{fig:kin_metrics} assesses other morphological measurements. In the top-left panel, we contrast the minor-to-major axis ratio with the middle-to-major axis ratio, colour-coded by the gas disc-to-total mass ratio. The annotations denote regions in the space of galaxy shapes corresponding to spheroidal, elongated, and disc-like morphologies \citep{vanderWel_2014,Pillepich_2019}. We find that \dbytgas agrees well with the morphological classification of discs, although we find elongated or spheroidal geometries for several instances of galaxies identified as discs using the gas angular momenta. In the top-right panel, we compare the minor-to-major axis ratio with the gas rotational velocity, again colour-coded by \dbytgas. On average, \vrot is larger for smaller \cbyagas and larger \dbytgas. However, individual cases exhibit high rotational velocities despite not being classified as a disc (i.e. $\dbytgas<0.25$), likely due to outflows.

In the bottom row of Figure~\ref{fig:kin_metrics}, we compare our fiducial gas disc-to-total mass ratio \dbytgas to three additional disciness metrics ($\vcirc/V_{\rm vir}$, $\sigmagas/\vcirc$, $\vbysigma$) for all galaxies in our sample, always evaluated within $\aperture$, and colour-coded by redshift. The individual panels also contain annotations to describe the direction of change in physical properties. Discs appear above a central concentration of about 2, tracing the underlying dependence on stellar mass (see Figure~\ref{fig:dbyt_vs_galprop}). High disc-to-total mass ratios are also frequent when the dispersion support is low, i.e., when $\sigmagas/\vcirc\lesssim1$ \citep{Orr_2020}. However, $\vbysigma$ does not clearly indicate when galaxies in our sample are discy, as \dbytgas is high for a range of $\vbysigma\sim0.5-2$. Crucially, the rotational support can reach large values despite having very low \dbytgas. These instances typically correspond to fast, outflowing gas that contaminates measurements of the maximum rotational velocities. We note that $\vbysigma$ may hence trace non-virial motions, such as inflowing/outflowing gas powered by accretion, mergers, and supernova or AGN feedback-driven outflows.

We conclude that galaxy gas morphologies (axis ratios) closely correspond to dynamical proxies of disciness (such as disc-to-total mass ratios, mass concentration, and dispersion support). However, we highlight the limitations of applying disciness metrics such as \vbysigma\, to low-mass galaxies at $z>5.5$. Commonly used kinematic properties such as $\vrot$ and $\sigmagas$ vary by factors $>10$ on very short timescales due to bursty star formation and feedback. These render individual measurements of \vrot and $\sigma$ highly susceptible to observational bias. Furthermore, even in our simulations, \vrot may be ill-defined due to the lack of a coherent rotating structure, and may instead correspond to in/outflow velocities. We therefore caution that disc classifications (especially for low-mass systems; see \citet{Liang_2025}) may not be conclusive, as they strongly depend on the method \citep{ForouharMoreno_2026,Bhagwat_2026} and the timing of the measurement during their burst cycles.

Challenges also extend to the disc-to-total mass ratio $D/T$, which is employed throughout this work and is based on the orbital circularity $\epsilon=j_{\rm z}/j_{\rm circ}$. Although $\epsilon$ is typically used to identify stellar morpho-kinematics \citep{Scannapieco_2009,Sotillo-Ramos_2022}, we apply the procedure here also for gas \citep[such as in][]{Hopkins_2023}. However, the circularity of the gas $\epsilon_{\rm gas}$ as computed from its angular momenta omits any contribution from the thermal pressure, which can further support the gas from collapsing radially. Thus, \dbytgas, measured in this work, is a slightly conservative estimate, as the disciness (or rotational support) would be higher if there were no pressure support.

In contrast, the stellar orbital circularity selection is likely biased high, as we neglect any contributions of non-discy morphological components (such as spheroids) to stars with $\epsilon_\star>0.7$, assuming all such stars to be in discy orbits. The $\epsilon>0.7$ threshold is itself somewhat arbitrary, and an optimal choice may vary with stellar mass \citep{Liang_2025}, or require more complex morphological determinants while using the gas/stellar energies and angular momenta \citep[see e.g.][]{Du_2019,Zana_2022}. We speculate that contributions of non-discy components are very low \citep[see][]{Scannapieco_2009}, and defer a more complex kinematic decomposition of stars based on $\epsilon_\star$ to future work. Finally, given a distribution of $\epsilon$, we labelled galaxies as discy if $D/T>0.25$ -- an arbitrary threshold based on visual inspection of the moment-0 and moment-1 maps of our simulated galaxies that broadly correspond to disc-like geometries. When using a higher threshold, disc lifetimes will decrease, but we find no qualitative differences in the connection between discs and episodes of intense star formation.

The gas in our simulated galaxies is dissipative and not virialised for most of its lifetime and is unbound in bursts by supernova feedback. We often find gas motions without a coherent and aligned angular-momentum direction. Rather, the resultant angular momentum $\vec{j}$ of the gas may vary or even oscillate over time \citep{Scannapieco_2009}. Moreover, the angular momentum of inflowing gas from larger scales may be misaligned with that of the inner rotating component, causing misalignment, e.g. when the disc is warped. These complexities could substantially affect the measurement of dynamical properties of high-$z$ galaxies. We find instances in our simulated galaxies when the gas in the nuclear region rotates out of plane from the rest of the disc. We also find several instances of morphologically identified discs that do not show a clear signature of disciness in their moment-1 (line-of-sight gas velocity) maps (see Figures~\ref{fig:discy_map_collage_gas}--\ref{fig:discy_map_collage_gasvel}). Nevertheless, a substantial fraction of star formation occurs during rotationally coherent phases.

Finally, the choice of aperture for measuring disciness (regardless of the definition) is crucial. In Section~\ref{sec:size_appendix}, we quantify the evolution and variation of our fiducial aperture $\aperture$ in comparison to the gaseous and stellar half-mass radii ($r_{\rm 1/2,gas}$ and $r_\star$), finding that it corresponds roughly to the stellar body of the galaxy. We also discuss therein the impact of measuring gas disciness within a larger aperture of $0.05\times\rcrit$, with no qualitative differences. At low stellar masses ($\lesssim10^7\,\Msun$), galaxies undergo rapid wet  compaction events, i.e., rapid gas inflows towards the galaxy centre that can cause a burst of star formation and a reduction in galaxy gas and stellar sizes ($r_{\rm 1/2,gas}$ and $r_\star$) by more than an order of magnitude \citep[e.g.][]{Zolotov_2015,McClymont_2025}. These compactions, which also seem to occur in VESTRAL \citep{Nelson_2026} render measurements based on the baryonic size (such as in observations) to scatter significantly in time, purely due to varying aperture.\footnote{Such small spatial extents can only be resolved currently at these redshifts with lensed observations \citep{Adamo_2025}.} Our fiducial choice, based on the halo virial radius, is less susceptible to such \textit{baryonic} variations, while closely following the average stellar extent of the galaxy.

These numerous challenges in measuring galaxy kinematics, even in simulations of low-mass ($<10^9\,\Msun$) galaxies, motivate alternative methods such as the use of integrated velocity dispersions or linewidths to quantify unresolved gas motions. However, disentangling rotational motion from dispersion in low-mass systems remains difficult, especially given JWST's sensitivity to the warm ionised medium, which is more susceptible to strong outflows than the cold gas. Future developments in ALMA and PRIMA will improve this situation and help constrain the timing and physical regimes for disc formation.


\section{Conclusions}
\label{sec:conclusions}

In this paper, we present results on the formation of early galactic discs using the VESTRAL simulations \citep{Nelson_2026}, a suite of cosmological hydrodynamical galaxy formation simulations in the first $\sim 1$\,Gyr (run until $z=5.5$). The galaxies studied in this paper span stellar masses of $10^{5-9}\,\Msun$ and halo masses of $10^{8-10}\,\Msun$ at $z=5.5$. The physical model is designed for ultra-high $\sim3-24\,\Msun$ baryon mass resolution, with sub-parsec spatial resolution. The interstellar medium is multiphase, with resolved supernovae tracked via individual massive stars \citep{Smith_2026a}.

We quantify the emergence of discs (Figure~\ref{fig:intro_figure}) using the orbital circularity parameter $\epsilon$, defining disc gas/stars as those with $\epsilon>0.7$ (Figure~\ref{fig:epsilon_profile}). Galaxies are classified as discy or non-discy based on whether their disc-to-total mass ratio, $D/T$, exceeds 0.25. All quantities are measured within 1.5 per cent of the virial radius, which can be up to 100 pc (Figure~\ref{fig:size_evolution}). Our main results are as follows:

\begin{itemize}
    \item We find transient as well as long-lived, rotationally-supported gas discs in galaxies at $z>5.5$ (Figures~\ref{fig:discy_map_collage_gas},~\ref{fig:discy_map_collage_gasvel} and~\ref{fig:kinematics_evolution}, top). These discs can form and be disrupted intermittently (Figure~\ref{fig:discy_map_sequence}), with disc lifetimes typically below 30 Myr but as long as 300 Myr (Figure~\ref{fig:disc_lifetimes}).
    \item Gas discs appear above a stellar mass of $3-4\times10^6\,\Msun$, a baryon fraction of $\sim0.7$, and a stellar fraction of $\gtrsim0.8$, suggesting that gas in galaxies forms discy structures around a high central concentration of stars (Figures~\ref{fig:dbyt_vs_galprop} and~\ref{fig:kin_metrics}). More massive galaxies tend to have higher degrees of gas disciness, with several continuous periods of large disc-to-total mass ratios across cosmic time.
    \item A high fraction of star formation occurs when the gas is discy, with stellar masses increasing by up to a factor of $\sim3$ in short periods of tens of Myr (Figure~\ref{fig:gasdisc_freq}). This rise in star formation is associated with an apparent increase of the instantaneous galaxy star formation efficiency, up to 100 per cent (Figure~\ref{fig:SFE_hist}).
    \item These gas discs typically form around a highly dense nuclear region of stars, which could enable star formation at progressively larger galactocentric radii. After a few to tens of Myr, gas discs are disrupted by feedback from supernovae (Figure~\ref{fig:kin_galprop_evolution}). The massive young stars explode and expel gas from the centres of galaxies, enabling inside-out growth and temporary quenching of star formation (Figure~\ref{fig:insideout_sf}). In some cases, stellar feedback is insufficient to destroy the disc, allowing star formation and the discy morphology to persist.
    \item Despite the gas forming discs with several instances of $\dbytgas>0.25$, the stars typically form less discy structures (Figures~\ref{fig:discy_map_collage_stars},~\ref{fig:kinematics_evolution}, bottom, and~\ref{fig:gas_dbyt_vs_star_dbyt}). However, young stars with ages less than 10\,Myr typically are the most discy, inheriting gas dynamics at birth.
    \item The transience of gas discs implies that instances of gas outflows and non-virial motions caused by stellar feedback can also produce large rotational velocity values (Figure~\ref{fig:kin_metrics}). Thus, for low-mass galaxies, the ratio of rotational velocity to velocity dispersion of the gas, i.e., $\vbysigma$, does not serve as an unambiguous quantity to describe whether a galaxy is a disc or not.  
\end{itemize}

Crucially, and amid unavoidable complexities related to the identification of disc structures even in simulations, we find that VESTRAL predicts gaseous (and to a lesser extent, stellar) discs at very early cosmic epochs and low stellar masses (above a few $10^6\Msun$). Bursts of star formation are strongly linked to the gas dynamics of our galaxies, and we find evidence for the formation of discs \emph{during} such star formation episodes rather than after it ends \citep{Ma_2017}. These results provide a novel numerical perspective on the transient disciness of typical (although low-mass) star-forming galaxies as early as $z\sim10$. Moreover, such rapid disc formation at early cosmic epochs hints at a more evolved population of massive disc galaxies at similar redshifts as observed with JWST and ALMA \citep{Rowland_2026}.

Although we qualitatively agree with other numerical studies on the role of central concentration in disc formation via gas inflows \citep{Hopkins_2023,Semenov_2026, Yao_2026}, we do not establish a causal link for this dependency. The presence of nuclear star clusters (as seen in VESTRAL galaxies, \textcolor{blue}{Pillepich et al. in prep}) may also play an important role in enabling the formation of gas discs. Furthermore, the geometry of the gas could support the expulsion of metals perpendicular to the disc orientation into the intergalactic medium, thereby enriching the outskirts of the halo (\textcolor{blue}{Kapahtia et al. in prep}).

The transient nature of gas discs is likely tied to a shallow gravitational potential, which allows them to be disrupted by supernova feedback powered by intense bursts of star formation, thereby producing outflows (\textcolor{blue}{Smith et al. 2026}). Discs may also be affected by mergers \citep{Dekel_2020}, or feedback from (super)massive black holes \citep{Nelson_2026} that may grow rapidly in the early Universe (\textcolor{blue}{Kurinchi-Vendhan et al. in prep}). These effects may appear in conjunction with discy periods, thereby complicating their role in regulating star formation in transient discs. We aim to perform a detailed analysis of why gas discs form and when they are stable, and assess the impact of mergers on the nature of star formation in VESTRAL galaxies in future work (\textcolor{blue}{Rohr et al. in prep}). We will also explore the importance of multiphase gas on the emergence of discs in relation to the resolved effect of supernovae across cold, warm and hot gas phases (\textcolor{blue}{Saha et al. in prep}).

Finally, our work pertains to galaxies with $M_\star\lesssim10^{9}\,\Msun$ at $z=5.5-12.5$, i.e., our galaxy sample is focused on lower halo and stellar masses than are often observed using \textit{resolved} (and non-lensed) JWST observations. A systematic comparison of simulated VESTRAL galaxies with observations would require detailed forward modelling of gas and stellar emission, which we leave to future work. We also stress the increasing computational expense of simulating massive halos at solar-mass resolution, underscoring the importance of resolved observations of low-mass galaxies, which are currently at the edge of JWST programs \citep{Adamo_2025}. Simultaneously, future simulations, including ultra-high-resolution studies for low-mass systems and coarser-resolution studies for high-mass systems, will provide clear theoretical insight into observational problems in early galaxy formation \citep{Somerville_2026}. Together, these efforts will uncover crucial insights into the episodic and efficient growth of high-redshift galactic discs.

\section*{Acknowledgements}

RA thanks Simon C. O. Glover, Shalini Kurinchi-Vendhan, Chris Byrohl, the GC Theory group at the Max Planck Institute for Astronomy (MPIA), and the organisers and participants of the Nordita workshop ``Zoom-in views of galaxy disks across cosmic time" for several helpful discussions. RA and AP acknowledge funding from the European Union (ERC, COSMIC-KEY, 101087822, PI: Pillepich). RA is a fellow of the International Max Planck Research School for Astronomy and Cosmic Physics at the University of Heidelberg (IMPRS-HD). DN acknowledges funding from the Deutsche Forschungsgemeinschaft (DFG) through an Emmy Noether Research Group (grant number NE 2441/1-1). RSK acknowledges financial support from the ERC via Synergy Grant ``ECOGAL'' (project ID 855130) and from DFG in project ``STARCLUSTERS'' (funding ID KL 1358/22-1). This work is supported by the Deutsche Forschungsgemeinschaft (DFG, German Research Foundation) under Germany's Excellence Strategy EXC 2181/1 - 390900948 (the Heidelberg STRUCTURES Excellence Cluster). The simulations have been partly run on compute time awarded under the CosmoGASSISM project on the HoreKa and HoreKa 2 supercomputers at the National High-Performance Computing Center NHR@KIT, funded by the Ministry of Science, Research and the Arts Baden-Württemberg, by the Federal Ministry of Education and Research, and the state governments participating in the National High-Performance Computing (NHR) joint funding program (Project ID p0024779, PIs: Nelson/Smith). The authors acknowledge support by the High Performance and Cloud Computing Group at the Zentrum für Datenverarbeitung of the University of Tübingen, the state of Baden-Württemberg through bwHPC and the German Research Foundation (DFG) for funding under Project number 455787709 (bwForCluster BinAC 2). Additional simulations and analysis has used the Vera cluster of the MPIA, as well as the Raven and Viper clusters, all operated by the Max Planck Computational Data Facility (MPCDF). RA acknowledges the use of AI (Grammarly) to improve the grammatical accuracy of the text and verified all outputs.


\section*{Data Availability}
 
Data related to this publication is available on request from the corresponding author. The simulations themselves will be publicly released in the future, with data and access structures similar to the IllustrisTNG release \citep{Nelson_2019a}.

\bibliographystyle{mnras}
\bibliography{main.bib}


\appendix

\section{Dynamical measurement aperture and galaxy sizes}
\label{sec:size_appendix}

\begin{figure*}
    \centering
    \includegraphics[width=0.475\textwidth]{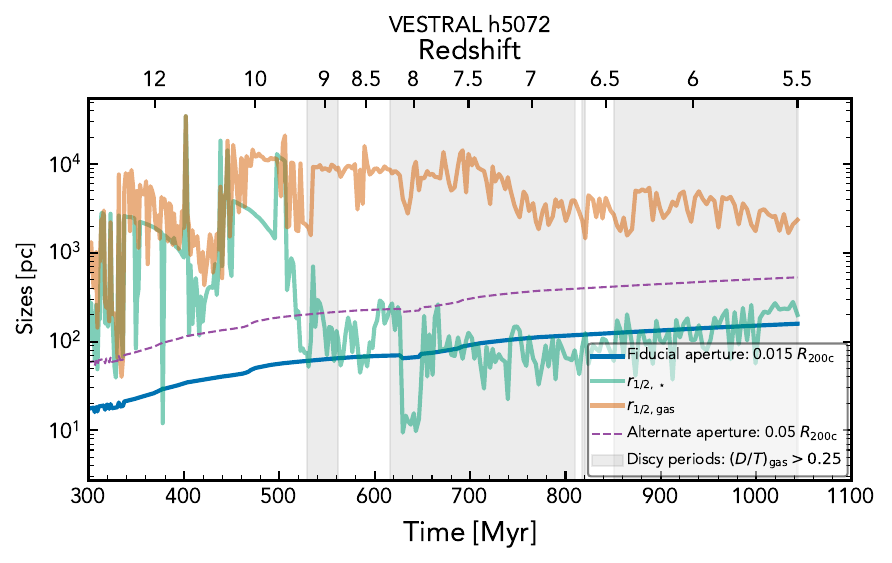}
    \includegraphics[width=0.475\textwidth]{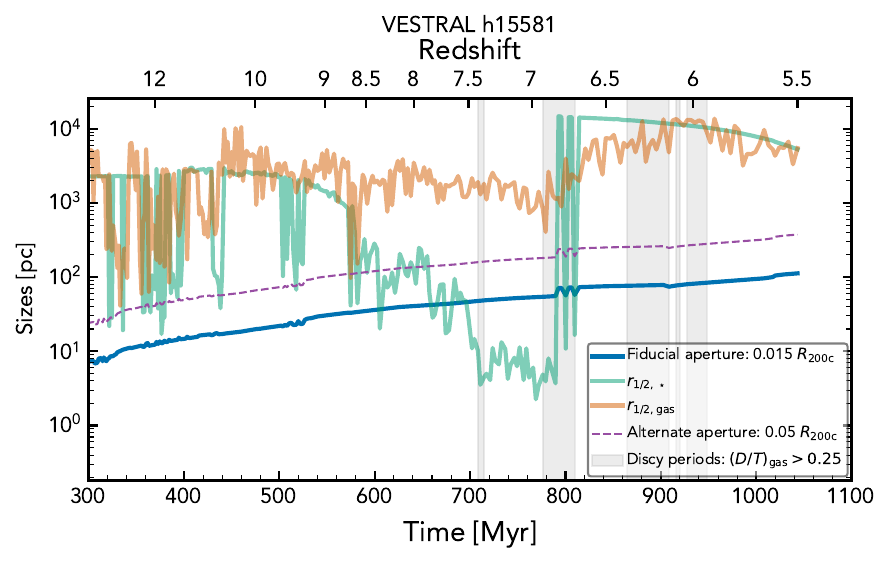}
    \includegraphics[width=0.475\textwidth]{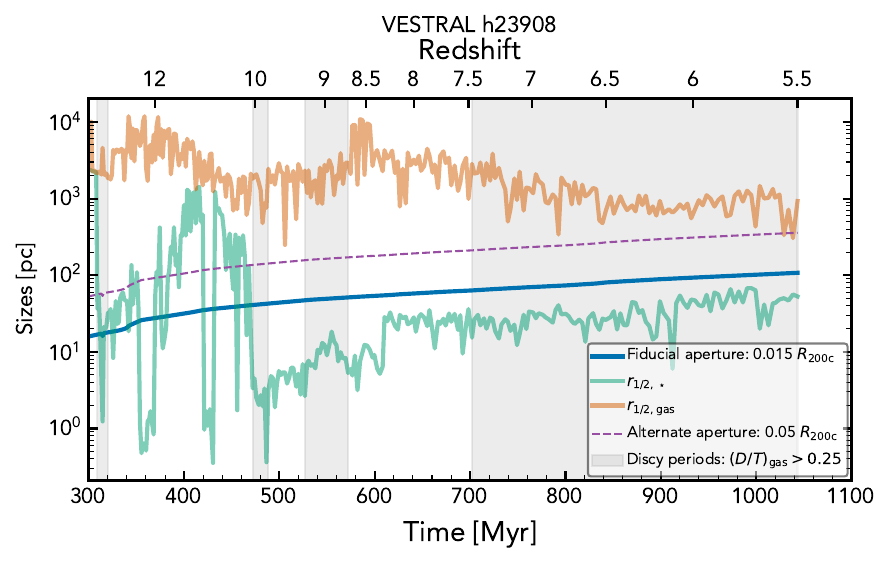}
    \includegraphics[width=0.475\textwidth]{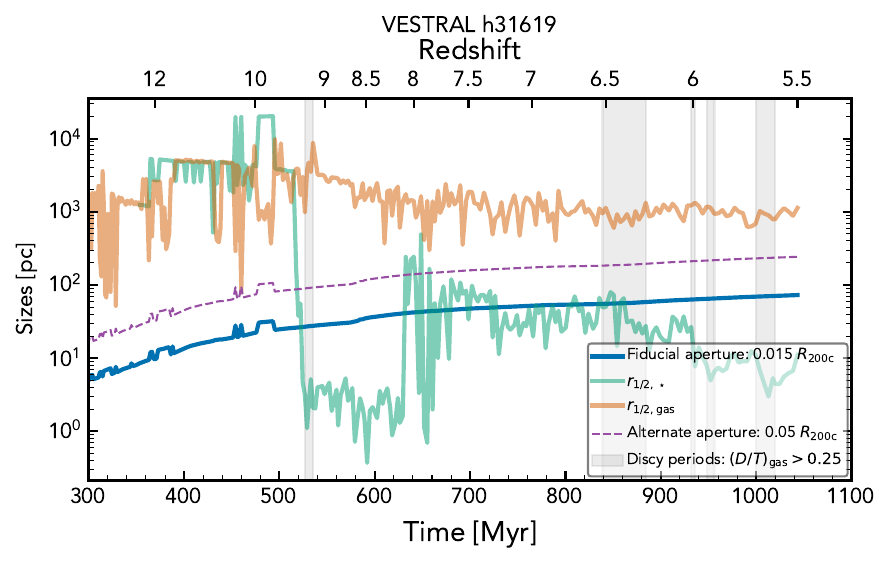}
    \includegraphics[width=0.475\textwidth]{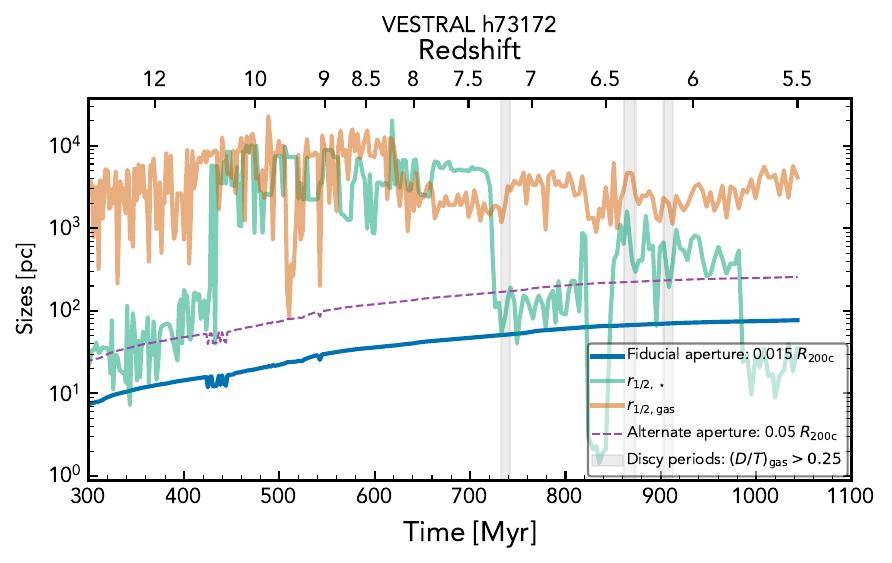}
    \includegraphics[width=0.475\textwidth]{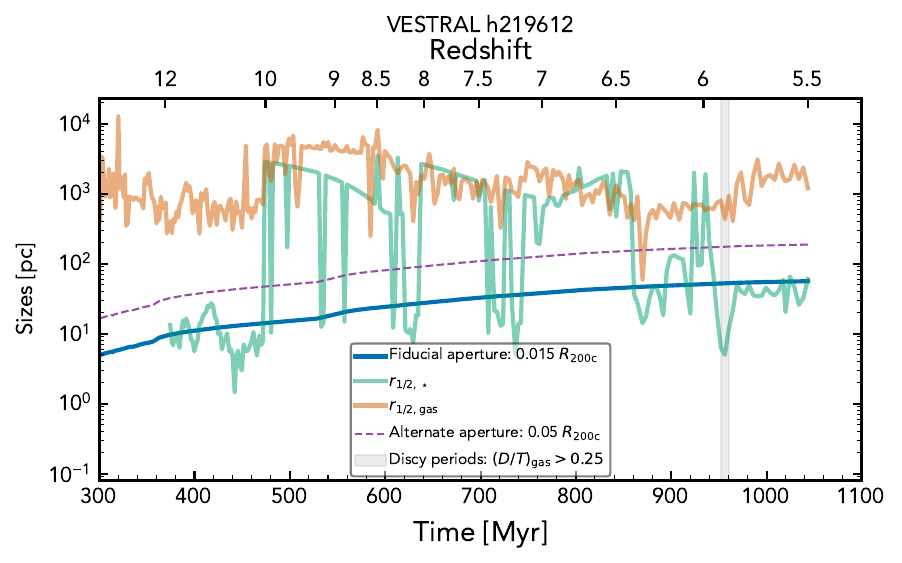}
    \includegraphics[width=0.475\textwidth]{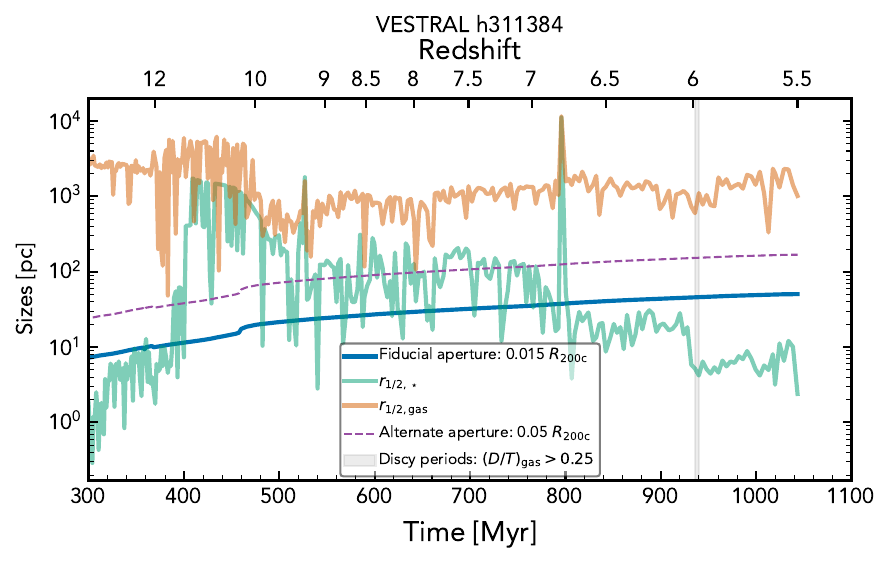}
    \includegraphics[width=0.475\textwidth]{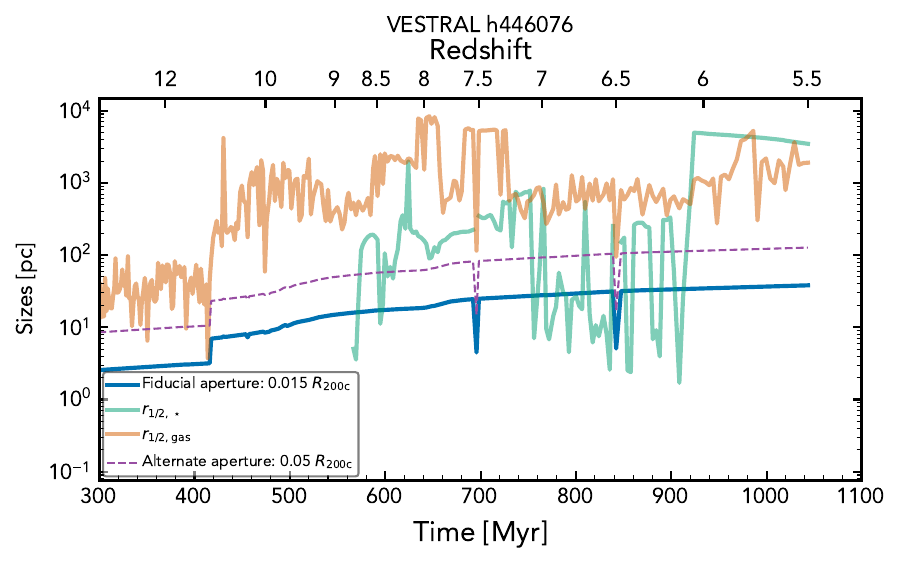}
    \caption{\textbf{Comparison of the fiducial aperture adopted throughout to the galaxy gas and stellar sizes.} We show the time evolution of the fiducial aperture \aperture, the stellar and gas half-mass radii ($r_{1/2,\star}$ and $r_{\rm 1/2,gas}$), and the alternate aperture $0.05\times\rcrit$, for VESTRAL target galaxies from $z=5.5-12.5$ in blue, green, orange and purple, respectively. The grey shaded regions indicate discy periods ($\dbytgas>0.25$). The fiducial aperture is generally comparable to the stellar half-mass radius, but with minimal variations.}
    \label{fig:size_evolution}
\end{figure*}

\begin{figure*}
    \centering
    \includegraphics[width=0.95\textwidth]{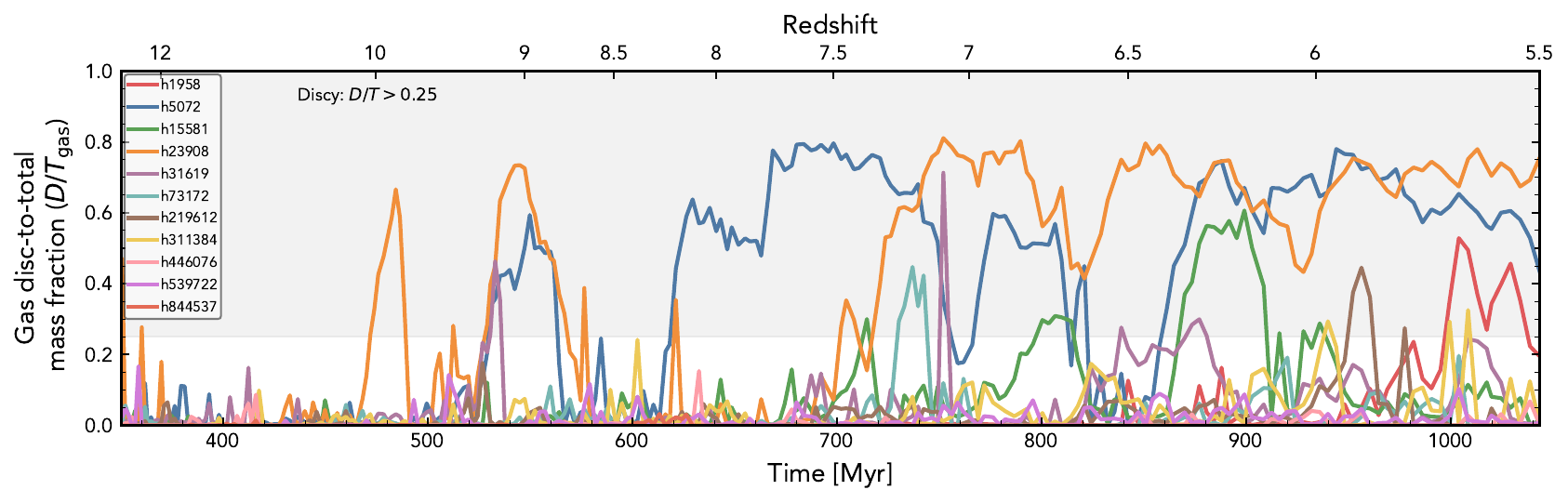}
    \includegraphics[width=\textwidth]{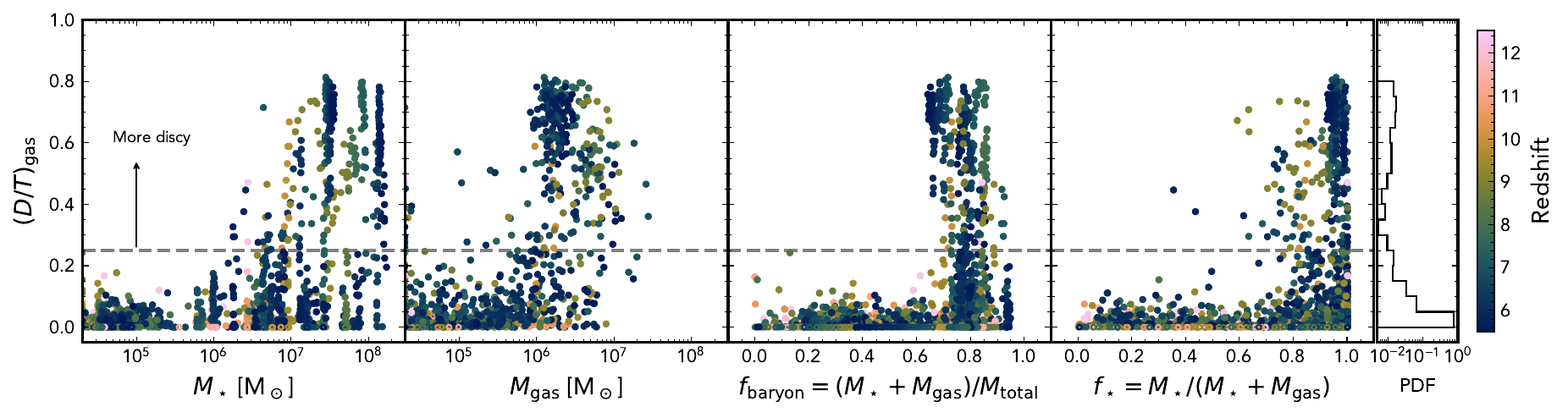}
    \caption{\textbf{Disciness of the gas in a larger aperture} of 0.05$\times\rcrit$. The top panel depicts the time evolution of gas disc-to-total mass ratio \dbytgas of VESTRAL target galaxies from $z=5.5-12.5$ (identical to the top panel of Figure~\ref{fig:kinematics_evolution}). The bottom panel shows the trends of \dbytgas with stellar mass, gas mass, baryon fraction, and stellar fraction (identical to Figure~\ref{fig:dbyt_vs_galprop}). The disciness reduces as more gas is in non-discy orbits at large radii. The trends with global galaxy properties remain the same, and discs appear at high stellar masses, baryon and stellar fractions.}
    \label{fig:alt_aperture_dyn}
\end{figure*}

Throughout this work, we used an aperture of $\aperture$ to measure all galaxy properties, such as disc-to-total mass ratios ($D/T$), stellar mass, and star formation rates. We provide a comparison of this aperture to galaxy sizes, i.e., the 3D half-mass radii of gas and stars ($r_{1/2,\star}$ and $r_{\rm 1/2,gas}$). We also show an alternate aperture of 0.05$\times\rcrit$. In Figure~\ref{fig:size_evolution}, we present the time evolution of the fiducial aperture and the gas and stellar half-mass radii for 8 VESTRAL target galaxies from $z=5.5-12.5$. Grey shaded regions indicate discy periods of the gas.

The fiducial aperture grows from $\lesssim10$ to $\sim$100 pc over cosmic time. Since it is related to the halo virial radius, it generally increases monotonically and smoothly across redshift. In contrast, the gas and stellar half-mass radii vary even by factors of $>10$, driven by star formation and gas expulsion modifying the central matter content (see also Figure~\ref{fig:all_kin_galprop_evolution}). The gaseous extent of VESTRAL galaxies can be as large as hundreds of parsecs. The stellar body is much smaller, typically at tens of parsecs, owing to the high central stellar surface density \citep{Nelson_2026} and the presence of nuclear star clusters (\textcolor{blue}{Pillepich et al. in prep}). Furthermore, ``wet compaction events" \citep[see also][]{Zolotov_2015,McClymont_2025} occur in some cases during discy periods, i.e., when the stellar size drops by several orders of magnitude. The measurement aperture used in this work compares well with the stellar body of the galaxy on average but is less susceptible to the variability that affects baryons. However, it is small compared to the galaxy's gaseous extent. These comparisons are also qualitatively valid for the alternate aperture of $0.05\times\rcrit$.

To assess the effect of a larger aperture on the measurement of gas disciness, we recompute the disc-to-total mass ratio \dbytgas for gas within $0.05\times\rcrit$ for every instance of each of the VESTRAL galaxies in our sample. This new aperture is more than three times larger than the fiducial value of $\aperture$, but still smaller than the gas half-mass size (see Figure~\ref{fig:size_evolution}). For ease of comparison, we still orient the galaxy using the same ``face-on" vector as earlier, which is computed using the gas angular momenta within $\aperture$.

Figure~\ref{fig:alt_aperture_dyn} shows the time evolution of the recomputed gas disciness in the larger aperture (top panel) and its relation to global galaxy properties, namely, the stellar mass \Mstar, gas mass \Mgas, baryon fraction $f_{\rm baryon}$, and stellar fraction $f_\star$ (bottom panel). \dbytgas is systematically lower compared to the fiducial value (see Figure~\ref{fig:kinematics_evolution}), as gas beyond $\aperture$ is more often in non-discy orbits, or has angular momentum that is misaligned with that of gas within $\aperture$. These reduce the duration of discy periods across the galaxy's lifetime (note, however, that the threshold of $\dbytgas>0.25$ for discy periods can be adjusted to reconcile this discrepancy). However, the qualitative trends are similar. Namely, \dbytgas can vary rapidly during the galaxy's lifetime, and discs appear above a stellar mass of $\sim3-4\times10^6\,\Msun$, $f_{\rm baryon}\gtrsim0.7$ and $f_\star\gtrsim0.8$. We conclude that measuring disciness within a larger aperture does not alter our statements about the emergence of discs. Rather, the fiducial aperture provides a closer link to the galaxy's stellar body (see Figure~\ref{fig:size_evolution}), thereby motivating its use throughout this work.

\section{Disciness and star formation in other VESTRAL target galaxies}
\label{sec:all_timeseries}

\begin{figure*}
    \centering
    \includegraphics[width=0.91\textwidth]{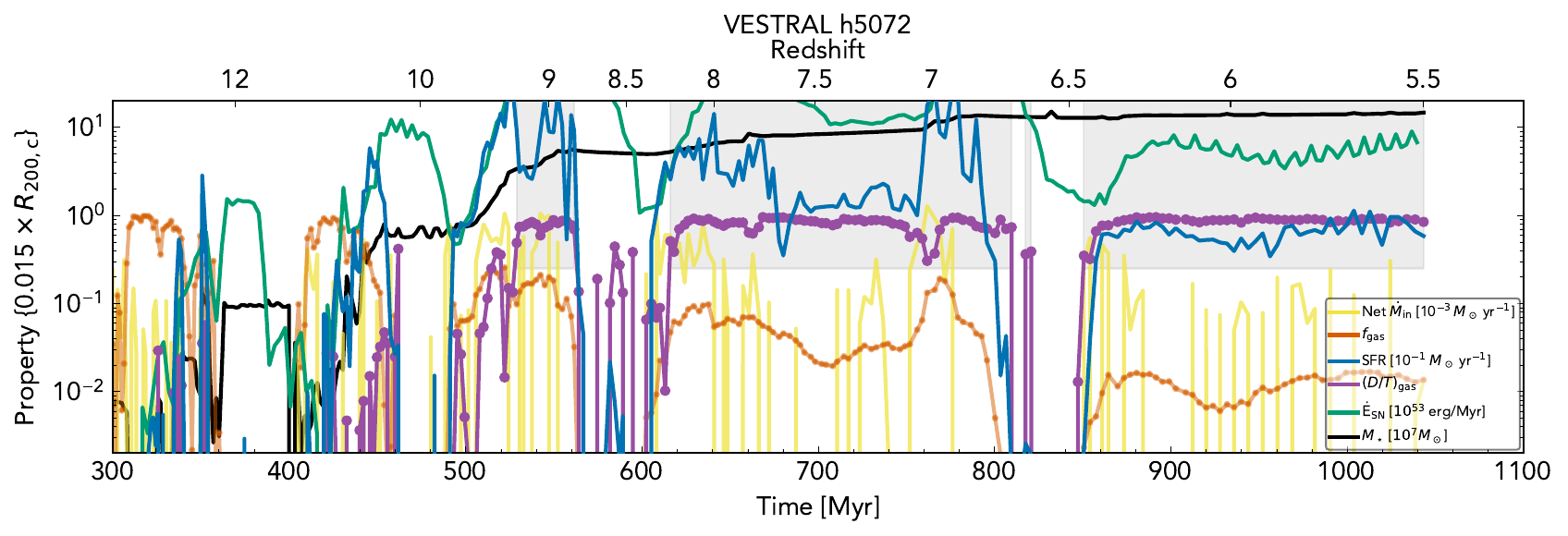}
    \includegraphics[width=0.91\textwidth]{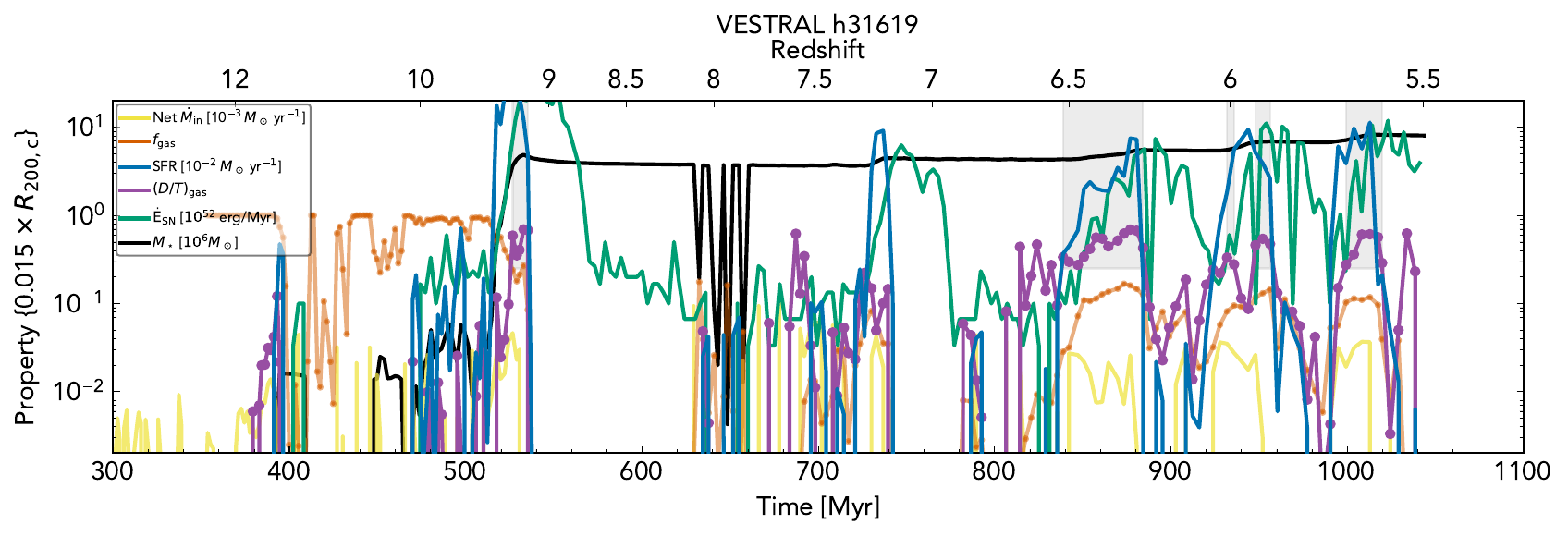}
    \includegraphics[width=0.91\textwidth]{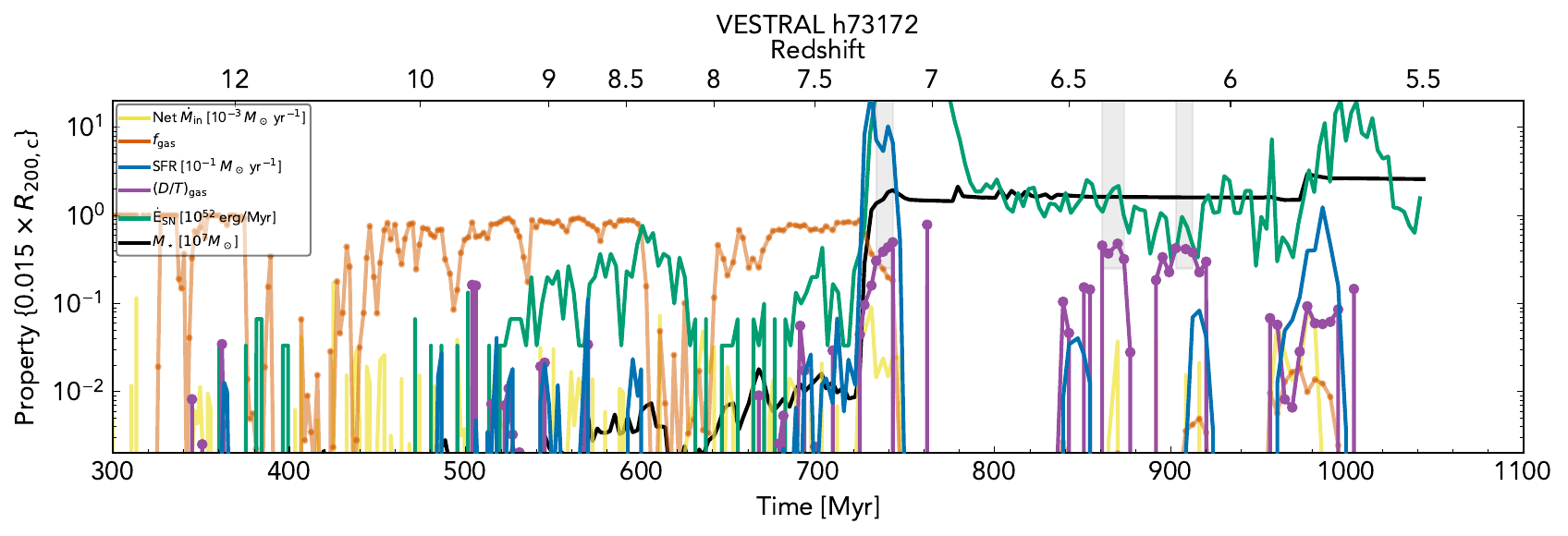}
    \includegraphics[width=0.91\textwidth]{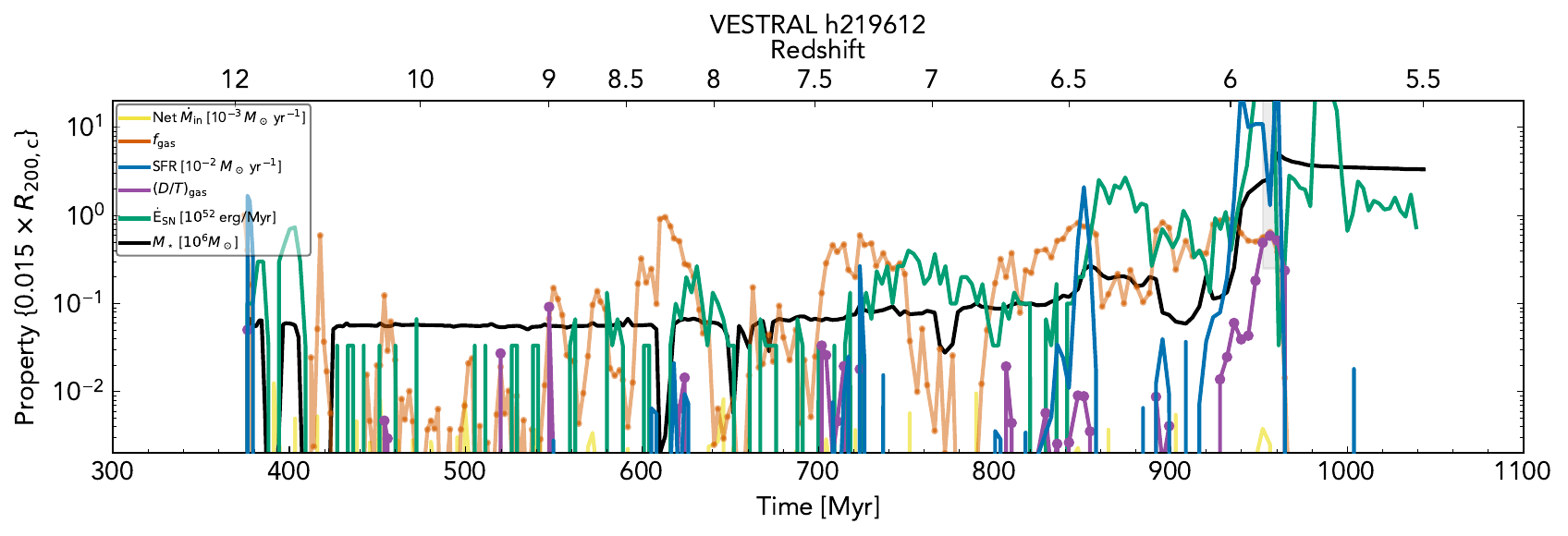}
    \caption{\textbf{Time evolution of galaxy properties as in Figure~\ref{fig:kin_galprop_evolution} but for other VESTRAL galaxies}. Quantities and annotations are as in Figure~\ref{fig:kin_galprop_evolution}. Also here we highlight with grey shaded regions contiguous discy periods ($\dbytgas>0.25$) that last longer than 3 Myr.}
    \label{fig:all_kin_galprop_evolution}
\end{figure*}

In Section~\ref{subsec:cycle_disc}, we described the close temporal correspondence between the disciness of the gas and the growth of stellar mass (or star formation rate) in an example galaxy, h23908. Here, we briefly summarise the results for four other VESTRAL target galaxies: h5072, h31619, h73172, and h219612. These galaxies are representative of the diversity of halo mass and stellar mass ranges in our full sample (see Table~\ref{tab:sample}) that host discs at some period in their cosmic history (h446076, h539722 and h844537 never form discs).

Figure~\ref{fig:all_kin_galprop_evolution} shows the time evolution of global galaxy properties alongside the gas disciness for four other VESTRAL target galaxies in approximately decreasing order of halo mass from top to bottom. Qualitatively, the chronology of events is similar: gas inflow is followed by intense bursts of star formation while the gas is discy (see grey shaded regions). The stellar mass grows rapidly during such periods, sometimes even by orders of magnitude (see h31619 and h73172). The disc is then disrupted by feedback from supernovae. We note, however, that star formation can also occur apart from discy periods, such as during mergers or at early times in irregular morphologies (see h219612 and h5072).

\label{lastpage}
\end{document}